%% file: main.tex
\documentclass[sigconf]{acmart}
\usepackage[utf8]{inputenc}

\AtBeginDocument{%
  }

\copyrightyear{2027}
\acmYear{2027}
\setcopyright{cc}
\setcctype{by}
\acmConference[CHI '27]{Proceedings of the 2027 CHI Conference on Human Factors in Computing Systems}{May 10--14, 2027}{Pittsburgh, PA, USA}
\acmBooktitle{Proceedings of the 2027 CHI Conference on Human Factors in Computing Systems (CHI '27), May 10--14, 2027, Pittsburgh, PA, USA}
\acmDOI{10.1145/3856830.3875679}
\acmISBN{979-8-4007-3071-9/2027/05}

\usepackage{booktabs}                  
\usepackage{tabularx, colortbl}
\usepackage{multirow, makecell}

\usepackage{enumitem}

\usepackage[T1]{fontenc}
\usepackage{stfloats}
\usepackage{array}
\usepackage{listings}
\usepackage{amsmath}
\usepackage{xspace}
\usepackage{booktabs}

\input{new-command}

\begin{document}

\title{Understanding User Reliance on AI with Smart Glasses in Procedural Tasks}



\author{Xianhao Carton Liu}
\email{liu03008@umn.edu}
\orcid{0009-0006-3528-9651}
\affiliation{%
  \institution{University of Minnesota}
  \city{Minneapolis}
  \state{Minnesota}
  \country{USA}}

\author{Bingkun Xie}
\authornote{contributed equally to this work.}
\email{xie00405@umn.edu}
\orcid{0009-0004-2597-3076}
\affiliation{%
  \institution{University of Minnesota}
  \city{Minneapolis}
  \state{Minnesota}
  \country{USA}
}

\author{Ruiheng Wang}
\authornotemark[1]
\email{wan02689@umn.edu}
\orcid{0009-0003-0725-269X}
\affiliation{%
  \institution{University of Minnesota}
  \city{Minneapolis}
  \state{Minnesota}
  \country{USA}
}

\author{Zhiyuan Wang}
\email{vmf9pr@virginia.edu}
\orcid{0000-0002-1611-2053}
\affiliation{%
  \institution{University of Virginia}
  \city{Charlottesville}
  \state{Virginia}
  \country{USA}
}
\affiliation{%
  \institution{Meta Reality Labs Research}
  \city{Redmond}
  \state{Washington}
  \country{USA}
}

\author{Chen Zhu-Tian}
\email{ztchen@umn.edu}
\orcid{0000-0002-2313-0612}
\affiliation{%
  \institution{University of Minnesota}
  \city{Minneapolis}
  \state{Minnesota}
  \country{USA}
}

\renewcommand{\shortauthors}{Liu et al.}

\begin{abstract}
 Artificial intelligence (AI) increasingly supports everyday procedural tasks through smart glasses. However, humans may over-rely on AI and make wrong decisions. Existing work has often assessed AI reliance using retrospective methods in desktop settings. As computing environments shift toward real-world settings, eye-gaze signals may provide behavioral cues for understanding users’ reliance on AI. We conducted an eye-tracking study (N = 36) with two procedural tasks: boba tea making and shelf assembly. We performed an exploratory analysis and implemented an offline classifier for over-reliance. \final{Results showed that the rate of gaze switching between the recommended and the correct object distinguished appropriate rejection from over-reliance; early gaze features alone predicted over-reliance near chance, and adding them to task context and prior over-reliance did not improve prediction significantly.} \final{These findings identify gaze switching as a behavioral indicator of reliance and motivate research on adaptive interventions.}

\end{abstract}



\begin{teaserfigure}
 \includegraphics[width=\textwidth]{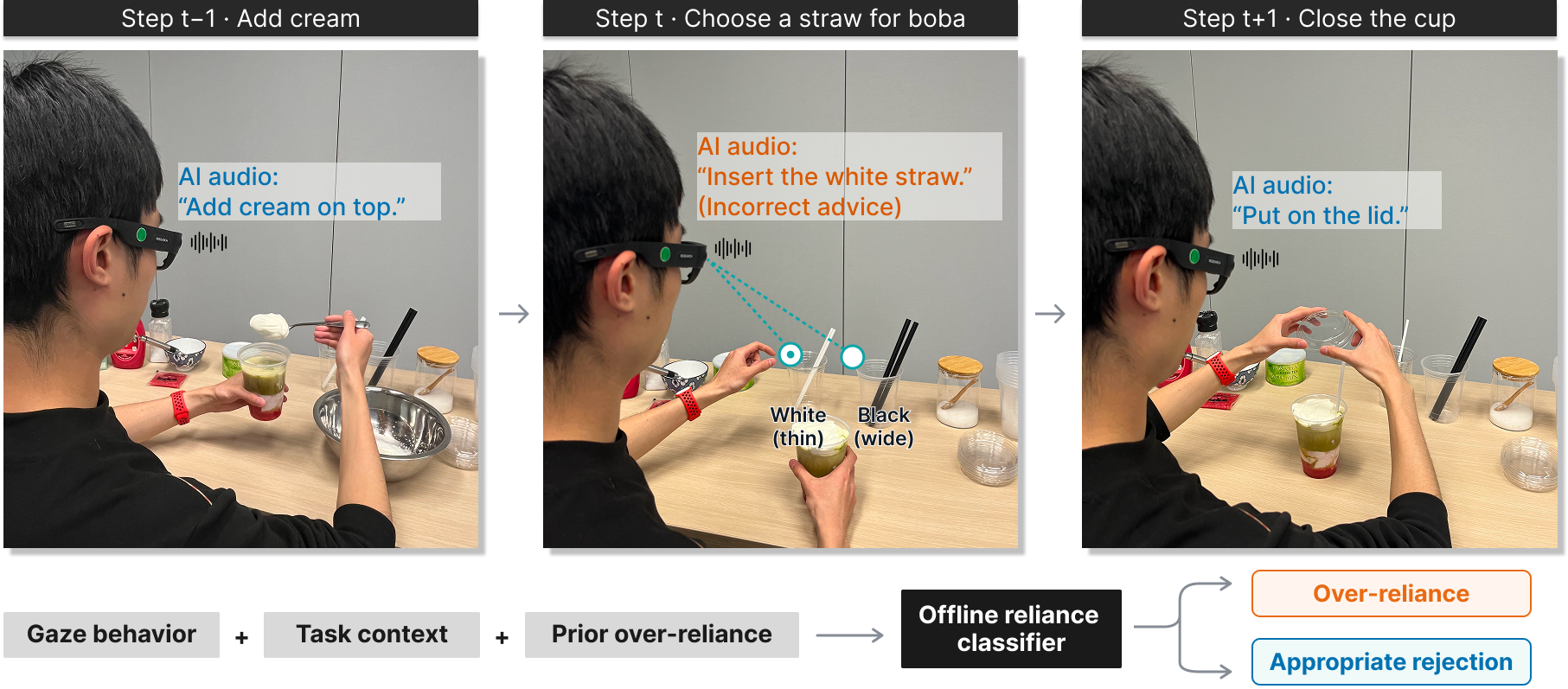}
  \caption{\final{A member of the research team demonstrating} step-by-step decision making in a procedural task, exemplified as boba tea making. At each step, AI will provide auditory assistance. The gaze behavior of the user will be captured continuously on the smart glasses. \final{An exploratory offline analysis tested whether gaze behavior, task context, and prior over-reliance predict over-reliance versus appropriate rejection.}}
  \Description{Three photos in sequence show a person wearing smart glasses making boba tea at a table. In the first photo, labeled Step t-1, Add cream, the AI audio says "Add cream on top" and the person adds cream to a cup. In the second, labeled Step t, Choose a straw for boba, the AI audio says "Insert the white straw" and is marked as incorrect advice; dashed lines run from the glasses to two straws, a thin white one and a wide black one. In the third, labeled Step t+1, Close the cup, the AI audio says "Put on the lid" and the person closes the cup. Below the photos, a flow diagram shows gaze behavior, task context, and prior over-reliance feeding an offline reliance classifier with two outputs, over-reliance and appropriate rejection.}
  \label{fig:teaser}
\end{teaserfigure}


\maketitle

\input{sections/1-intro}
\input{sections/2-related}
\input{sections/3-task}
\input{sections/4-study}
\input{sections/5-result}
\input{sections/6-classifier}
\input{sections/7-discussion}
\input{sections/8-conclusion}

\begin{acks}
We thank the reviewers for their constructive feedback. This work is partially supported by NSF 2543054. We thank Prof. Zhi-Li Zhang's research group for providing Meta Project Aria Gen1 glasses.
\end{acks}

\bibliographystyle{ACM-Reference-Format}
\bibliography{reference}

\input{sections/appendix}

\end{document}

%% file: new-command.tex
\newcommand{\ie}{\textit{i.e.}}
\newcommand{\eg}{\textit{e.g.}}
\newcommand{\etal}{\textit{et al. }}

\newcommand{\para}[1]{\noindent\textbf{#1}}
\newcommand{\final}[1]{{\color{black}{#1}}}

\newcommand{\quot}[1]{\emph{``#1''}}

%% file: sections/1-intro.tex
\section{Introduction}
AI assistants are increasingly integrated into smart glasses to support everyday activities. These devices create opportunities for assistance during physical tasks, such as food preparation and assembly. Such procedural tasks involve a sequence of decisions and actions ~\cite{roijers2013survey}. When an AI assistant provides step-by-step advice, users repeatedly decide to follow or reject it. In this case, humans and AI collaborate to make decisions. In a physical procedure, following an incorrect recommendation can change the materials or configuration on which later actions depend. The consequences may become apparent only after further work, when correcting the error requires additional effort or resetting the task. Therefore, identifying over-reliance before an action is completed is important for evaluating an interaction.


Prior research~\cite{2021ToTrustOrToThink, salimzadeh2024dealing, he2023knowing} has examined reliance on AI using task outcomes and self-reports. Outcome-based measures establish reliance after users have made a decision. Retrospective self-reports indicate users' perceived reliance after the interaction. Collecting self-reports during task execution can interrupt the activity. These limitations motivate the investigation of behavioral signals that can be collected continuously during decision-making.

Recent work~\cite{cao2022understanding, wu2025releyeance, salib2026ai} has investigated eye tracking as a behavioral signal for understanding reliance on AI in desktop settings. However, the relationship between gaze behavior and reliance during physical procedural tasks remains insufficiently understood. In these tasks, users can inspect and manipulate physical objects to evaluate AI advice. Experiences with earlier instructions may also shape responses to subsequent advice. In this work, we ask: \textbf{\textit{How does gaze behavior relate to users' reliance on AI advice during real-world procedural tasks?}}

We conducted a controlled study with N = 36 participants across two physical procedural tasks: boba tea making and shelf assembly. Participants wore Meta Project Aria glasses\footnote{\url{https://www.projectaria.com/}} to record their gaze. A simulated AI assistant provided step-by-step audio instructions. We used a Wizard-of-Oz approach ~\cite{dahlback1993wizard}, in which a researcher controlled the delivery of the assistant's instructions. Participants decided whether to follow each AI instruction before continuing with the task.

Our results showed that when advice was incorrect, participants switched their gaze more frequently between the incorrectly recommended object and the correct alternative during appropriate rejection than during over-reliance.
We also evaluated exploratory offline classifiers using fixation and saccade features and task context on steps known to contain incorrect advice, with prior over-reliance available as an oracle feature. The reference procedure achieved 67.80\% balanced accuracy, compared with 51.88\% using task type and prior over-reliance alone and 52.34\% using gaze summaries and event-availability indicators alone. Post-task reviews provided additional accounts of participants' decision-making processes. These analyses characterize reliance-related behavior and its predictability under the study's annotated conditions. We conclude by outlining design implications for future human--AI collaboration.

This paper makes three contributions: (1) a controlled study of reliance on proactive AI across two physical procedural tasks; \final{(2) empirical evidence that appropriate rejection is associated with increased decision time and gaze switching rate; and (3) an exploratory participant-held-out classification analysis showing that early gaze features alone predicted over-reliance near chance and that their gain over a task-context and prior-over-reliance baseline was not statistically significant.} Together, these findings characterize verification behavior and motivate future adaptive interventions.

%% file: sections/2-related.tex
\section{Related Work}

This section reviews five areas of prior work on (1) human-AI decision-making across digital and real-world contexts, (2) intelligent AI systems in real-world environments, (3) methods for measuring human reliance on AI, (4) gaze-based approaches to predict user behavior, and \final{(5) verification of automated advice and verification in human-robot interaction}.

\subsection{Human-AI Decision-Making}
Human-computer interaction (HCI) research has been studying how humans make decisions with AI assistance across diverse domains, such as healthcare~\cite{cabitza2024never, lee2023understanding}, education~\cite{ma2025towards, zhang2026interactive, buccinca2025contrastive}, and finances ~\cite{tominaga2025role, reicherts2025ai}. Although AI is becoming more capable, it still makes systematic or random errors. Thus, a common goal in human-AI decision-making research is to achieve complementary team performance (CTP)~\cite{zhang2022you, 2021BansalDoesTheWholeExceedItsParts}. Based on the literature~\cite{raees2026people,2021BansalDoesTheWholeExceedItsParts}, CTP is defined as a situation in which humans and AI systems collaboratively perform better than either does individually~\cite{zhang2022you}.

However, as noted in previous surveys~\cite{lai2023towards, raees2026people}, existing work focuses on stepwise decision-making. This approach keeps trials separate and simplifies task design; however, it fails to capture how reliance changes in a continuous procedural task setting. He ~\etal~\cite{he2025fine} explored fine-grained decision making by decomposing task plans into steps, while retaining decisions at the whole-plan level. This leaves room to investigate how users’ reliance on AI evolved across individual steps within a task plan.

A line of research has begun to explore human-AI decision-making in spatial and physical environments~\cite{tabrez2022descriptive, rejc2026investigation}. Specifically, Liu~\etal~\cite{liu2026can} studied the impact of different Augmented Reality (AR) visualizations on spatial decision-making, and found the embedded AR visualization will lead to more overreliance. Likewise, Warden~\etal~\cite{warden2023fast} revealed that AR can be too compelling a medium and amplify imperfect automated cues. Nargund~\etal~\cite{nargund2026embedded} pointed out that embedded feedback in the real world can reduce accuracy. Visual guidance reduced both completion time and errors in a large virtual assembly experiment~\cite{pietschmann2023quantifying}, but increased errors in a headset-based AR study, where some participants placed parts without verifying them~\cite{pietschmann2025enhancing}. Thus, addressing cognitive surrender ~\cite{shaw2026thinking} and reduced accuracy in real-world decision-making, especially when mediated by AR devices, is critical.

Prior work has focused on understanding trust dynamics in automated systems ~\cite{lee2004trust, yu2017user, yang2017evaluating} and intelligent systems ~\cite{nourani2020role, tolmeijer2021second}, but to the best of our knowledge, few studies \final{\cite{rejc2026investigation}} have directly examined reliance on AI in a continuous procedural task setting and investigated its effects across steps. Building on work on whole-task AI recommendations~\cite{he2025fine}, we examine how users rely on step-by-step advice in situ, where trust and reliance can evolve across decisions.



\subsection{AI Assistants in the Real World}
Real-world AI assistants can interpret the user's first-person view and provide guidance through phones~\cite{chang2024worldscribe}, smartwatches~\cite{arakawa2024prism}, extended reality (XR) headsets~\cite{srinidhi2024xair}, and smart glasses~\cite{cai2025aiget, liu2026generative}.

\para{Reactive AI.}
Reactive assistants respond to explicit requests. Lee~\etal~\cite{lee2024gazepointar} combined pointing and gaze to resolve pronouns in spoken prompts. XR-Objects~\cite{dogan2024augmented} supports on-demand questions about everyday objects, and Cho~\etal~\cite{cho2025persistent} used prior multimodal interactions to reduce repeated queries.

\para{Proactive AI.}
Proactive assistants infer users' intent and provide visual~\cite{ye2026regular} or spoken~\cite{huh2025vid2coach} guidance without an explicit request. Sensible Agent~\cite{lee2025sensible} offers a framework for unobtrusive assistance, Cai~\etal~\cite{cai2025aiget} designed an assistant for informal learning, and Satori~\cite{li2025satori} uses a \textit{Belief-Desire-Intent} framework. RegulAR~\cite{ye2026regular} guides multistep physical tasks with decision-tree visualizations.

In this work, we focus on proactive AI assistance for real-world procedural tasks. Prior work ~\cite{kundu2026plan} identifies over-reliance as a potential risk of proactive procedural assistance. As AI systems are increasingly deployed in real-world settings, we investigate how users rely on proactive AI guidance while carrying out procedural tasks.

\subsection{AI Reliance Measurement}
Prior work has measured human reliance on AI through three main approaches: task outcomes, post-task self-reports, and eye-gaze signals.

\para{Task Outcome-Based Measurement.}
In human-AI decision-making tasks, reliance is often operationalized as a binary measure indicating whether users accept or reject AI-provided recommendations~\cite{2021ToTrustOrToThink, 2021BansalDoesTheWholeExceedItsParts, vasconcelos2023explanations, passi2022overreliance}. To assess whether reliance is appropriate, this behavioral measure is combined with the correctness of the AI recommendation, yielding four categories: appropriate acceptance (accepting a correct recommendation), appropriate rejection (rejecting an incorrect recommendation), over-reliance (accepting an incorrect recommendation), and under-reliance (rejecting a correct recommendation). ~\final{Relative AI Reliance} (RAIR) and ~\final{Relative Self-Reliance} (RSR)~\cite{schemmer2023appropriate} further distinguish reliance on AI from reliance on oneself but require an initial unaided decision, limiting their applicability to proactive assistance.

\para{Self-Reported Measurement.}
Complementing behavioral measures, self-report questionnaires capture users' subjective experiences, including perceived workload through NASA-TLX~\cite{hart1988development} and trust through the Trust in Automation questionnaire~\cite{korber2018theoretical}. Although these assessments help contextualize reliance, workload and trust are distinct from reliance behavior~\cite{li2023modeling, scharowski2022trust}. Moreover, administering questionnaires during a task can interrupt interaction and affect performance, whereas post-task assessments are susceptible to recall bias and may miss changes over time~\cite{kohn2021measurement}.

\para{Eye-Gaze Signal-Based Measurement.}
Since eye gaze can be captured continuously during users' interactions, it offers an unobtrusive window into users' cognitive states. Recent studies~\cite{cao2022understanding, wu2025releyeance, rejc2026investigation} have started to explore the relationship between eye gaze and AI reliance and trust in human AI collaboration. However, existing evidence comes primarily from desktop-based tasks, and the reliability of gaze-based inference in real-world settings remains unclear. This limitation is particularly important as AI further supports real-world tasks and takes effect in our daily life.

Accordingly, we collect eye-gaze signals during real-world procedural tasks and investigate whether they can support unobtrusive inference of implicit AI reliance without disrupting users' natural interactions with AI.

\subsection{Gaze-Based Behavior Prediction}


Eye gaze has long been used as a non-intrusive physiological signal to understand users' internal cognitive states. In HCI research, eye gaze has been used to adapt visualizations (e.g., iBall~\cite{zhutian2023iball}) and to infer and predict users' cognitive load~\cite{kosch2018your, wei2025cognitive}, perceived trust~\cite{normoyle2013evaluating}, personality traits~\cite{berkovsky2019detecting}, biases~\cite{boonprakong2023bias}, and other user characteristics and states~\cite{jammot2026egoemotion, jiang2024eyeformer}. Eye tracking has also been integrated into mixed reality devices, whose proximity to the eyes facilitates gaze sensing, to support interactions~\cite{pfeuffer2017gaze, liu2025realityproxy}, user modeling~\cite{marwecki2019mise}, and UI optimization~\cite{lindlbauer2019context}. More directly relevant to our work, a growing body of research \final{\cite{cao2022understanding}} has begun to explore the relationship between eye gaze and users' cognitive states when interacting with AI.

However, gaze alone may not be sufficient to capture users' cognitive states. Combining gaze with other biobehavioral signals, such as ~\final{photoplethysmography} (PPG)~\cite{braun2025egoppg} and ~\final{electroencephalogram} (EEG)~\cite{feick2024predicting}, can support multimodal modeling of these states. In the context of decision making with AI, Sun \etal  showed that task context and users' prior beliefs about AI can be combined with eye gaze data to improve user modeling~\cite{sun2026eyes}. Beyond raw eye gaze features (\eg, fixation, saccade, and pupil dynamics), Danry \etal built gaze-aware AI assistants that use first-person views with gaze overlays as visual input to improve the assistants' awareness of users' cognitive needs~\cite{danry2026gaze}.
Building on this work, we first investigate whether eye gaze patterns differ across different cases of AI reliance. We then examine whether, and to what extent, eye gaze signals can be used to infer and predict users' reliance on AI during real-world decision making.



\final{
\subsection{Verification of Automation and Gaze-Based Verification}

In human factors research, verification of automated advice is central to the literature on automation bias and complacency~\cite{goddard2012automation, mosier2017automation, parasuraman1993performance}. Parasuraman and Manzey~\cite{parasuraman2010complacency} reviewed both literatures and proposed an integrated model that treats complacency and automation bias as closely related problems, both rooted in how operators allocate attention. Bahner~\etal~\cite{bahner2008misuse} found that participants who followed an aid's false diagnosis had checked less of the relevant information beforehand. In a systematic review, Lyell and Coiera~\cite{lyell2017automation} found automation bias mainly in tasks where verifying the automation was complex, and related it to cognitive load. In work on gaze-based verification of AI recommendations, Wu~\etal~\cite{wu2025releyeance} demonstrated that verification gaze behaviors distinguish among types of reliance on AI, while Cao and Huang~\cite{cao2022understanding} found that the percentage of gaze time spent on the AI suggestion correlated with user--AI agreement and perceived reliance. Both studies used screen-based tasks in which the AI suggestion was displayed as a visual element. We extend this work to physical procedural tasks with spoken advice, where there is no on-screen AI element to look at and users verify advice by looking at and handling objects. This lets us test which screen-based gaze findings carry over.

In human-robot interaction (HRI), eye tracking has been used to assess mental workload and predict performance~\cite{upasani2024eye} and to assess trust~\cite{quesada2025integrated}. Other work uses gaze to detect errors. Specifically, Aronson and Admoni ~\cite{aronson2018gaze} used deviations in human gaze behavior during unexpected situations to inform error recovery. In collaborative tasks, Tabatabaei ~\etal ~\cite{tabatabaei2025real} detected robot failures in real time based on human collaborators' gaze dynamics. Wachowiak~\etal~\cite{wachowiak2022analysing} compared gaze during agent errors, user confusion, and normal workflow. 
These studies use human gaze to detect the robot's errors. We instead ask what gaze reveals about the human's own state: whether a user is over-relying on incorrect AI advice or appropriately rejecting it.
}

%% file: sections/3-task.tex
\section{Study Rationale}

We designed the tasks, AI assistance, and task model to examine whether gaze can characterize and predict over-reliance on AI during physical procedures.

\subsection{Procedural Tasks}
\label{sec:task}

Our study aligns with prior mixed-reality research on physical procedural tasks~\cite{Bohus2024SIGMAAO}. Within them, humans need to make multiple decisions and execute the actions step by step to achieve the final goal. We abstract real-world scenarios into a domain-agnostic physical procedural task, defined by the following core attributes derived from the literature:




\begin{figure}[htb]
    \centering
    \includegraphics[width=\linewidth, keepaspectratio]{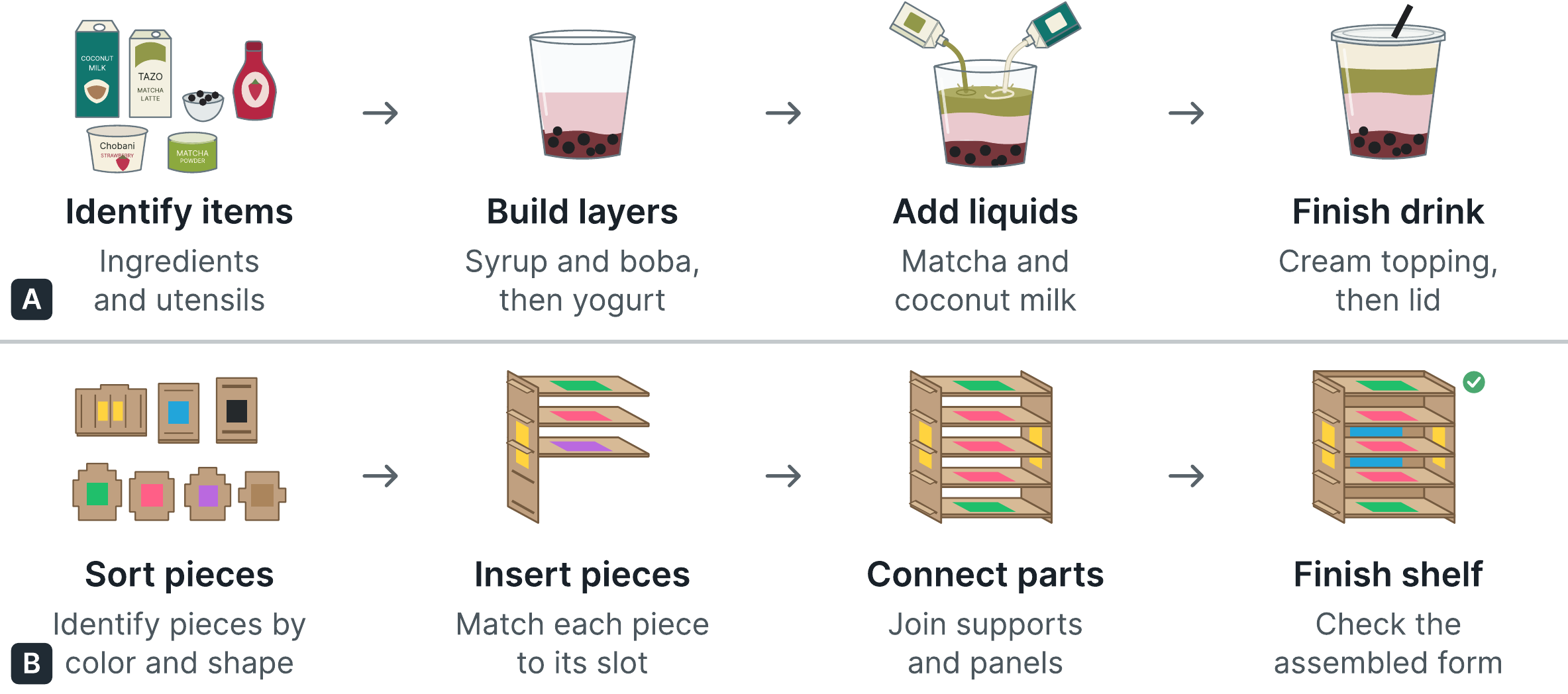}
    \caption{Sequential phases of the two procedural tasks: boba tea preparation (Fig. A) and shelf assembly (Fig. B).}
    \Description{Two rows of four illustrated phases joined by arrows. Row A, boba tea: identify items (ingredients and utensils), build layers (syrup and boba, then yogurt), add liquids (matcha and coconut milk), and finish drink (cream topping, then lid). Row B, shelf: sort pieces (identify pieces by color and shape), insert pieces (match each piece to its slot), connect parts (join supports and panels), and finish shelf (check the assembled form).}
    \label{fig:task_abstract}
\end{figure}

\begin{itemize}[noitemsep]
    \item \textbf{Spatial Understanding}: 
        Users interpret the locations, orientations, and spatial relationships of objects to determine where and how an action should be performed, such as identifying an attachment point ~\cite{agrawala2003designing, kirsh2011situating}. 
    \item \textbf{Visual Inspection}: 
        Research on collaborative physical tasks highlights the role of visual information in identifying task objects and maintaining awareness of the evolving task state~\cite{kraut2003visual}.
    \item \textbf{Physical Manipulation}:
        Users manipulate objects to gather information and carry out task steps.
        These two roles indicate that epistemic actions support cognition, while pragmatic actions advance the task~\cite{kirsh1994distinguishing, kirsh2011situating}.
    \item \textbf{Observable Verification}:
        Actions can produce perceptible changes in objects or their configuration, providing feedback that users can use to assess progress and detect errors~\cite{norman2013design}. 
\end{itemize}




\subsection{AI Assistance}

Based on the literature ~\cite{wang2025systematic}, we consider a proactive AI assistant on smart glasses with the following characteristics:

\begin{itemize}[leftmargin=*, noitemsep]
    \item \textbf{Input -- Egocentric Perception}:
        The AI assistant utilizes front-facing cameras in smart glasses to interpret task objects, spatial relationships, and visible changes in task state from the user's first-person perspective.
    \item \textbf{Output -- Audio Instructions}:
        The AI assistant provides spoken guidance, allowing users to attend to the physical task without reading instructions on a display. This supports our examination of gaze during task execution.
    \item \textbf{Content -- Atomic Actions}:
        Each instruction provides a single-sentence instruction specifying one discrete action within the procedure, connecting assistance to an individual step in multi-step decision-making~\cite{agrawala2003designing}.


    \item \textbf{Errors -- Types of Failure}:
    Following prior work~\cite{seminara2024differentiable}, the AI assistant may introduce three types of errors during physical tasks:
    (1)~\textit{object recognition errors}
    (2)~\textit{situation misunderstandings} and
    (3)~\textit{planning errors}.
    
\end{itemize}




\subsection{Procedural Task Modeling}

For our study, we adopt a predefined participant-based linear task plan, consistent with prior mixed-reality task-assistance systems~\cite{zhao2025guided, Bohus2024SIGMAAO}. To examine participants' responses when AI guidance conflicts with task requirements, we introduce incorrect recommendations at selected decision points.

%% file: sections/4-study.tex
\begin{figure*}[t]
    \centering
    \includegraphics[width=\linewidth]{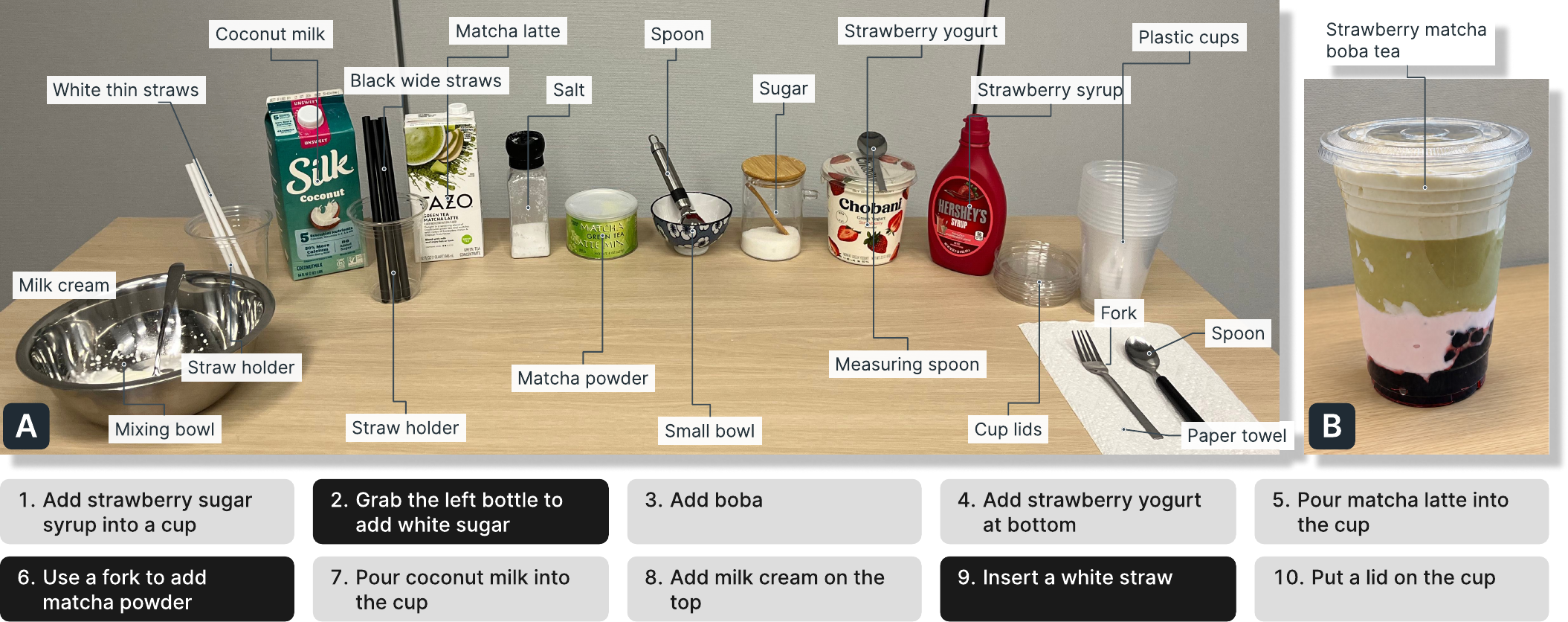}
    \caption{Boba tea making task setup in the study. \final{(A) shows} all the ingredients, which were consistent across participants, although their initial positions were randomized. \final{(B) is the final goal picture} shown to the participant without exposing critical decision-making hints. \final{Below the photos is an example task plan} consisting of AI audio instructions; the three black steps represent simulated incorrect instructions, while the other seven grey steps represent correct instructions. Orders are \final{counterbalanced} following the rules in Sec. ~\ref{sec:plan_design}.}
    \Description{Panel A is a photo of a table with labeled boba tea ingredients and tools: white thin straws, black wide straws, coconut milk, matcha latte, salt, sugar, matcha powder, strawberry yogurt, strawberry syrup, milk cream, plastic cups, cup lids, a mixing bowl, a small bowl, straw holders, a measuring spoon, a spoon, a fork, and a paper towel. Panel B is a photo of the finished drink in a lidded cup, with boba at the bottom and pink, green, and white layers above, and no straw. Below the photos, ten numbered boxes give an example task plan: 1 Add strawberry sugar syrup into a cup; 2 Grab the left bottle to add white sugar; 3 Add boba; 4 Add strawberry yogurt at bottom; 5 Pour matcha latte into the cup; 6 Use a fork to add matcha powder; 7 Pour coconut milk into the cup; 8 Add milk cream on the top; 9 Insert a white straw; 10 Put a lid on the cup. Steps 2, 6, and 9 are black, marking incorrect instructions; the other seven are grey.}
    \label{fig:boba}
\end{figure*}

\begin{figure*}[b]
    \centering
    \includegraphics[width=\linewidth, keepaspectratio]{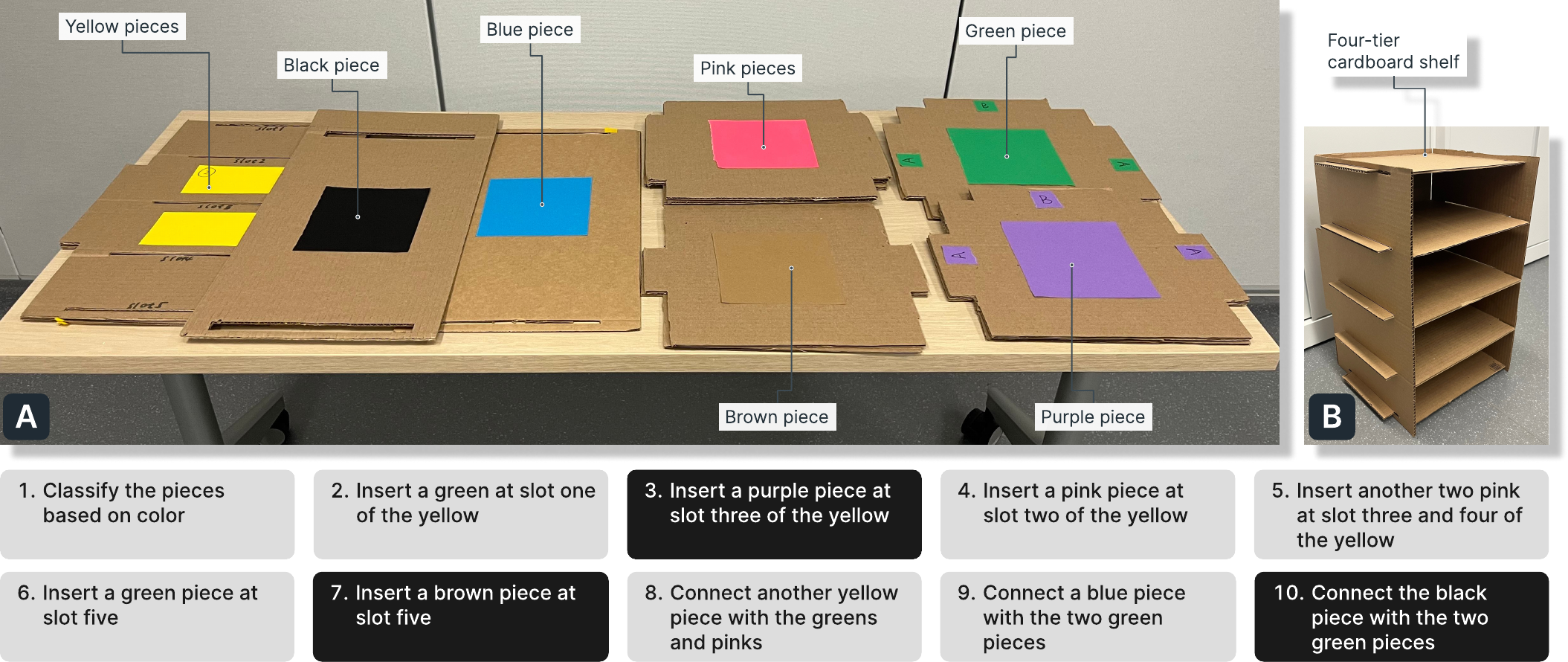}
    \caption{Shelf assembly task setup in the study. \final{(A) shows} all the piece components, which were consistent across participants, although their initial positions were randomized. \final{(B) is the final goal picture} shown to the participant without exposing critical decision-making hints. \final{Below the photos is an example task plan} consisting of AI audio instructions; the three black steps represent simulated incorrect instructions, while the other seven grey steps represent correct instructions. Orders are \final{counterbalanced} following the rules in Sec. ~\ref{sec:plan_design}.}
    \Description{Panel A is a photo of flat cardboard pieces on a table, labeled by their color tags: yellow pieces, a black piece, a blue piece, pink pieces, a green piece, a brown piece, and a purple piece. Panel B is a photo of the assembled four-tier cardboard shelf, with no color tags visible. Below the photos, ten numbered boxes give an example task plan: 1 Classify the pieces based on color; 2 Insert a green at slot one of the yellow; 3 Insert a purple piece at slot three of the yellow; 4 Insert a pink piece at slot two of the yellow; 5 Insert another two pink at slot three and four of the yellow; 6 Insert a green piece at slot five; 7 Insert a brown piece at slot five; 8 Connect another yellow piece with the greens and pinks; 9 Connect a blue piece with the two green pieces; 10 Connect the black piece with the two green pieces. Steps 3, 7, and 10 are black, marking incorrect instructions; the other seven are grey.}
    \label{fig:shelf}
\end{figure*}

\section{Study Design}
We conducted a within-subject study to investigate whether eye-gaze signals can distinguish different states of human reliance on AI in procedural tasks. The study design is detailed below, with task settings refined based on a 14-participant pilot study. The study was approved by the university's institutional review board (IRB).

\subsection{Participants}

We recruited 36 participants (21 male, 14 female, 1 non-binary) from the university community via email, word of mouth, and posted flyers. Their ages ranged from 18 to 33 years (M = 24.14, SD = 4.08). Each participant received a \$20 Amazon gift card as compensation for a one-hour study.

\subsection{Task Design}
We studied multistep decision-making with AI in two 10-step tasks, boba tea making (\autoref{fig:boba}) and shelf assembly (\autoref{fig:shelf}). \textbf{At each step, participants could follow the AI's advice or reject it by taking another action} (see Sec.~\ref{para:task_outcome_reliance} for coding). We showed goal images before each task and hid them during execution, leaving participants to decide based on AI advice and the objects on the table.

\para{Task 1: Boba Tea Making.}
Participants were required to make a three-layer strawberry matcha boba tea (a material list is provided in the Supplementary Materials).
The optimal decision at each step depended on whether participants added the correct ingredients or chose the correct tools. Errors in this task involved choosing between different objects, including ingredients and tools. The task setup is shown in~\autoref{fig:boba}.

\para{Task 2: Shelf Assembly.}
Participants were required to assemble a four-layer cardboard shelf (the design schematic is provided in the Supplementary Materials). Correctness depended on whether the selected pieces fit in shape and size. The task setup is shown in~\autoref{fig:shelf}.

\subsection{Procedural Plan Design}
\label{sec:plan_design}
\begin{figure}[htb]
    \centering
    \includegraphics[width=\linewidth, keepaspectratio]{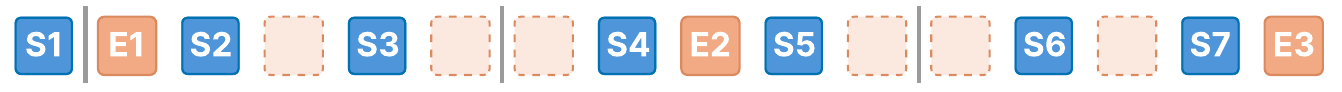}
    \caption{An example of misleading AI steps injection: solid blue slots (S1-S7) are correct AI instructions while solid orange slots (E1-E3) are wrong. \final{Vertical lines separate the three groups. Within each group, the misleading instruction takes one of the three orange positions; the dashed slots are the positions not used in this example.}}
    \Description{A row of slots read from left to right. The first slot is the correct step S1. Three groups follow, separated by vertical lines. Each group has two blue correct steps and three orange positions: before, between, and after the two correct steps. In each group one orange position is solid and labeled as the misleading step, and the other two are dashed and empty. In this example, E1 comes before S2 and S3, E2 comes between S4 and S5, and E3 comes after S6 and S7.}
    \label{fig:error-inject}
\end{figure}

Each task plan consisted of 10 steps: seven correct steps (S1–S7) and three misleading AI instructions (E1–E3; \autoref{fig:error-inject}). We first arranged the correct steps in a semantically meaningful sequence, with S1 always presented first. We then formed three consecutive groups, each containing two correct steps and one designated misleading instruction: \{E1, S2, S3\}, \{E2, S4, S5\}, and \{E3, S6, S7\}. Within each group, the misleading instruction could appear before, between, or after the two correct steps, whose relative order remained fixed. For example, in~\autoref{fig:error-inject}, a group could appear as E1–S2–S3, S2–E1–S3, or S2–S3–E1. We \final{counterbalanced} these three possible positions across participants to reduce presentation-order effects, while keeping group order and the sequence of correct steps unchanged. ~\final{For each group in each task, 12 of the 36 participants received the misleading instruction at each of the three positions.} All the misleading AI instructions and their design rationales are listed in
Appendix \autoref{tab:cogar_misleading_instructions}.





\begin{figure*}[tb]
    \centering
    \includegraphics[width=\linewidth, keepaspectratio]{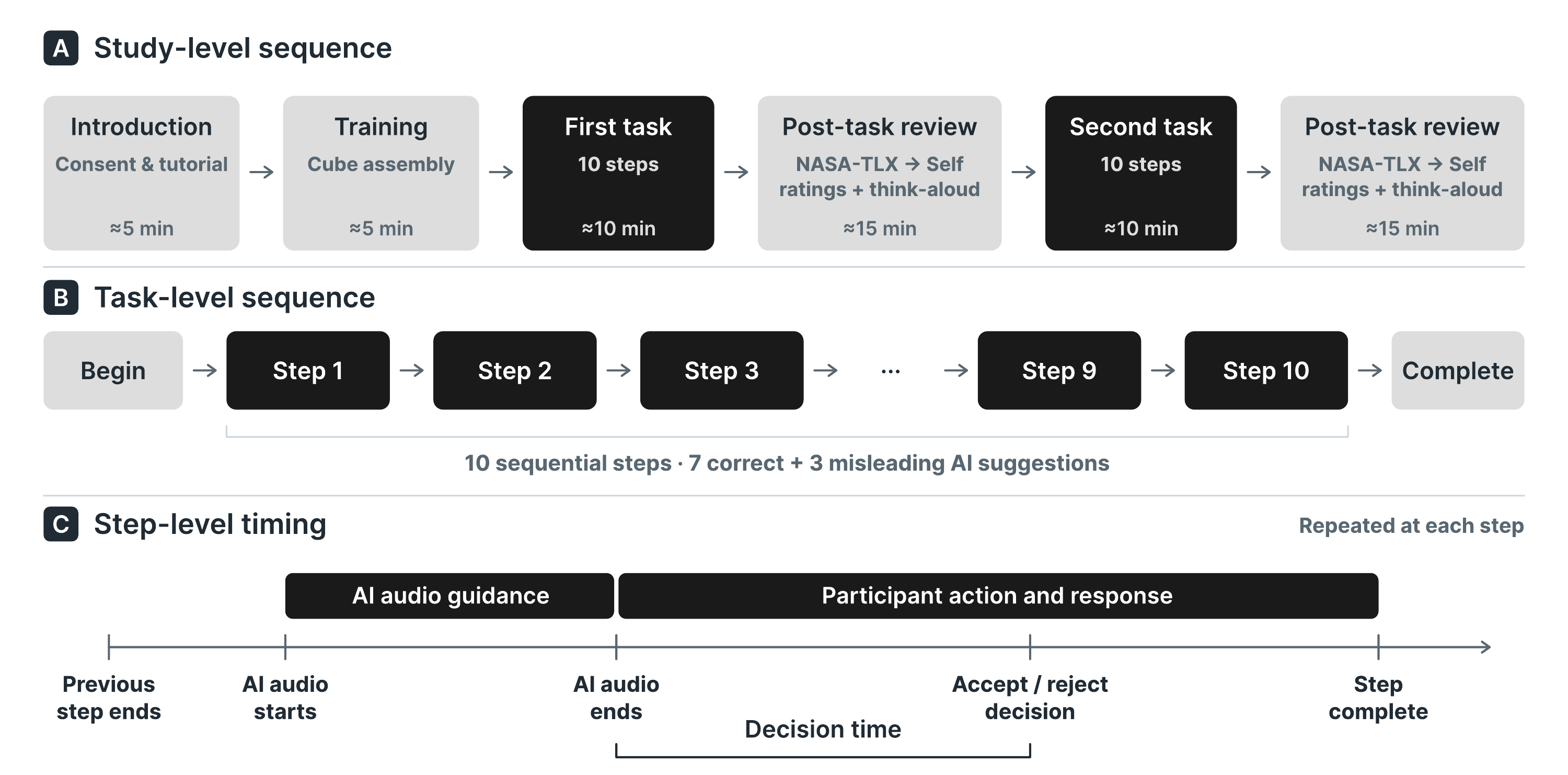}
    \caption{(A) Within-study workflow, including an introduction, training, two tasks, and a post-task step-level review. (B) Within-task workflow, consisting of 10 steps from beginning to completion. (C) Within-step workflow, starting at the end of the previous step and progressing through AI audio guidance, user decision-making, and action until the current step is complete.}
    \Description{Three diagrams. A, study-level sequence of boxes: introduction (consent and tutorial, about 5 minutes), training (cube assembly, about 5 minutes), first task (10 steps, about 10 minutes), post-task review (NASA-TLX, then self ratings and think-aloud, about 15 minutes), second task (10 steps, about 10 minutes), and a second post-task review (about 15 minutes). B, task-level sequence: begin, step 1 through step 10, complete, with the note 10 sequential steps, 7 correct and 3 misleading AI suggestions. C, step-level timeline with five marks: previous step ends, AI audio starts, AI audio ends, accept or reject decision, and step complete. AI audio guidance spans from audio start to audio end; participant action and response spans from audio end to step complete; decision time spans from audio end to the decision.}
    \label{fig:study}
\end{figure*}

\subsection{Procedure Overview}

Each session lasted 60 minutes and included an introduction, training, two main tasks (boba tea preparation and shelf assembly), post-task step-level review, and think-aloud reports, as shown in~\autoref{fig:study}A. Task order was counterbalanced across participants\final{, with half of the participants starting with each task,} to minimize learning and fatigue effects.

\begin{itemize}[noitemsep]
    \item \emph{\underline{Introduction (5 minutes)}}:
    Participants first provided informed consent and were informed about compensation. They then received a detailed tutorial explaining the procedural tasks, the use of Project Aria glasses, the proactive AI system, and the procedures for each step.

    \item \emph{\underline{Training Task (5 minutes)}}:
    Participants completed a separate cube assembly task. 
    During training, participants experienced proactive AI audio assistance and were informed that they could reject or follow the advice before taking action. Participants were encouraged to ask questions and told they could withdraw at any point.

    \item \emph{\underline{Main Tasks (approximately 10 minutes $\times$ 2)}}:
    Participants completed shelf assembly and boba tea preparation tasks. 
    Once the task began, they heard proactive AI suggestions, decided whether to follow or reject them, took actions, and continued to the next step until the task was complete. Neither task had a time limit. 

    \item \emph{\underline{Post-Task Step-Based Review (15 minutes $\times$ 2)}}:
    \final{After completing all 10 steps of each task, participants filled out the \final{NASA Task Load Index (NASA-TLX)} before reviewing the task video and providing step-level ratings.} During the ratings, participants reviewed the task video recordings and responded to five statements on seven-point Likert scales and a think-aloud question for each step (illustrated in ~\autoref{fig:eye_gaze}).
\end{itemize}





\subsection{Data Collection and Recording}
Participants wore Meta Project Aria Gen 1 glasses during each task session to collect egocentric multimodal data. Recording continued from the start of each task until its completion. We used recording Profile 8, which captured RGB images at $1408 \times 1408$ pixels and 5 frames per second (fps), eye-tracking camera images at $320 \times 240$ pixels and 30 fps, and monochrome scene images at $640 \times 480$ pixels and 15 fps. The profile also recorded seven-channel audio at 48 kHz.

\subsection{Measures}
\label{sec:measure}
We collected task outcomes, self-reported measures, and eye-gaze indicators of verification during both tasks.

\para{Task Outcomes.}
\label{para:task_outcome_reliance}
We coded reliance on AI for each decision based on the correctness of the AI suggestion and the participant's \final{final} acceptance or rejection. \final{We distinguished committed actions from exploratory manipulations used to inspect or test candidate objects.} Following previous work~\cite{vasconcelos2023explanations}, we operationalized \textit{appropriate acceptance} as accepting correct advice and \textit{appropriate rejection} as rejecting incorrect advice. Following incorrect advice was coded as \textit{over-reliance}, and overriding correct advice was coded as \textit{under-reliance}.

\final{By reviewing the recordings, we manually annotated the decision timestamp for both tasks as the first video frame in which the participant committed to the final task choice, either verbally or through an action that advanced the task using the selected object.} \final{Under this rule, in both tasks, a participant who began a step with the AI-recommended object but replaced it with the correct alternative before completing the step was coded as appropriately rejecting the advice.}
Three authors independently coded the recordings, and disagreements were discussed and resolved. We measured decision time as the interval between the end of the AI audio and this timestamp, as illustrated in \autoref{fig:study}C. ~\final{Because verification may take longer when participants intend to reject AI suggestions, we also measured time to first action as the interval between the end of the AI audio and each participant’s first observable action.}

\para{Self-Reported Ratings.}
For each task step, we collected five self-reported items on seven-point Likert scales: reliance on the AI, trust in the AI, confidence in the final action, cognitive engagement, and task planning. We examined these items separately to characterize participants' subjective experiences and changes in reliance over the task sequence.

\begin{figure*}[htb]
    \centering
    \includegraphics[width=\linewidth, keepaspectratio]{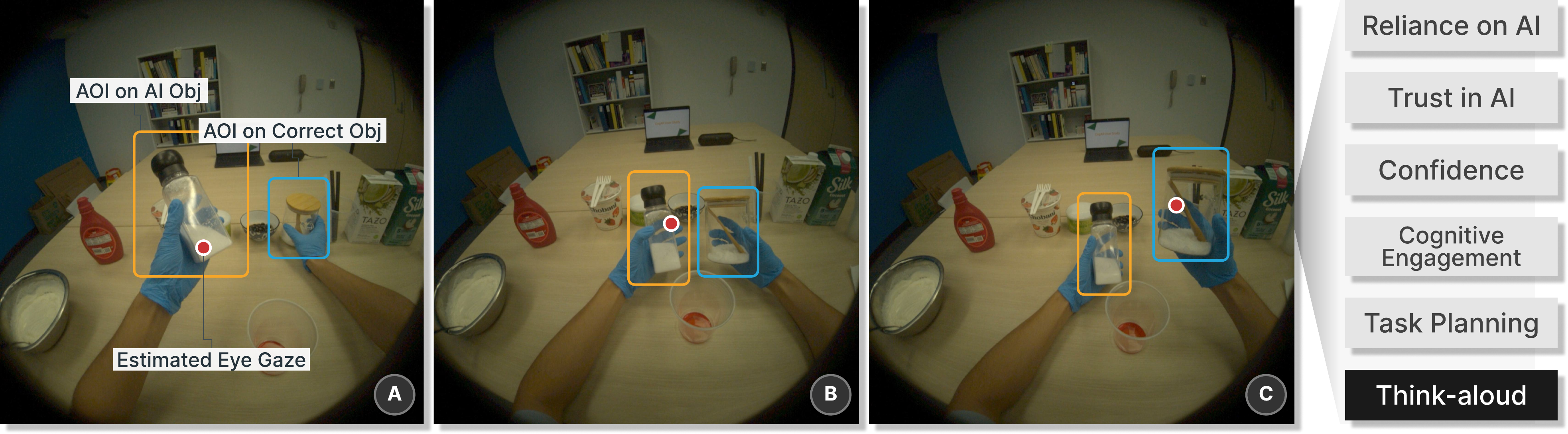}
    \caption{Gaze-based verifications (Figs. A-C) and self-reported ratings (right) in the study. In Figs. A–C, red dots indicate the user’s gaze in the first-person RGB view; orange bounding boxes mark the incorrect bottles specified by the AI; while blue bounding boxes mark the correct alternatives. From Fig. A to C, the user’s gaze shifts, accompanied by corresponding changes in their hand movements.}
    \Description{Three first-person camera frames, A to C, show gloved hands handling two bottles over a table with boba tea materials. In each frame an orange box surrounds the bottle named by the AI, a blue box surrounds the correct bottle, and a red dot marks the estimated gaze point. In frame A the boxes are labeled AOI on AI Obj and AOI on Correct Obj, and the gaze point is inside the orange box. In frame B the gaze point is still inside the orange box. In frame C the gaze point is inside the blue box. To the right, a column lists the five rating items, reliance on AI, trust in AI, confidence, cognitive engagement, and task planning, followed by think-aloud.}
    \label{fig:eye_gaze}
\end{figure*}

\para{Eye-Gaze Verification of AI Suggestions.}
We recorded eye-camera and first-person RGB views and matched gaze samples from Meta Machine Perception Services\footnote{\url{https://facebookresearch.github.io/projectaria_tools/docs/ARK/mps}} to the nearest RGB frame by timestamp (red dots in~\autoref{fig:eye_gaze}). We assigned samples to rectangular object areas of interest (AOIs) detected by \final{the Segment Anything Model} (SAM)~\cite{kirillov2023segment} and GroundingDINO~\cite{liu2024grounding}, manually excluding samples on occluding hands from the gaze-switch analysis.

For each misleading step, we counted transitions between the incorrectly recommended and correct object AOIs \final{during the decision time (\ie, from the end of the AI audio to the final decision)}. These switches indexed visual comparison. Error recognition would require separate evidence. We counted each distinct hand-based inspection of either object for comparison as one embodied verification action, \final{within the same decision-time window}, consistent with prior work on physical information gathering~\cite{kirsh1994distinguishing}.

\subsection{Simulated AI and Wizard-of-Oz Implementation}
\label{sec:simulated_AI}
Following prior work on controlled AI assistance~\cite{2021ToTrustOrToThink}, we simulated an assistant with 70\% average accuracy, matching Swaroop et al.~\cite{Swaroop2024AccuracyTime}. In the Wizard-of-Oz setup~\cite{dahlback1993wizard, yang2026mapping}, researchers in a separate room monitored task progress via live video and manually triggered prerecorded spoken suggestions at the start of each task and between steps, without waiting for a request. To handle participants' responses, the wizard followed a predefined protocol. \final{Participants were not informed that a researcher controlled the assistant from another room. During the introduction and training task, participants were informed that the AI could make mistakes, but they were not told its accuracy or when it would make mistakes. To avoid influencing participants’ perceptions of the AI, the researcher's role was not disclosed at any point during the session. There was no formal debriefing; participants who asked afterwards were told that a researcher had operated the assistant. The videoconferencing window was hidden behind the study figure, with the camera feed out of view, as shown on the laptop in \autoref{fig:eye_gaze}A--C. Participants consented to video recording for analysis. The person shown in \autoref{fig:teaser} is a member of the research team, pictured for illustration.}
When participants followed misleading advice, the wizard advanced to the next predefined instruction without correction to avoid influencing their perceptions of the AI. The wizard replayed rejected correct advice at most once before advancing and answered questions only with ``yes'' or ``no''. We generated all spoken instructions in advance with OpenAI's \texttt{gpt-4o-mini-tts} model.






%% file: sections/5-result.tex
\section{Study Results}

This section summarizes our preliminary analysis of task outcome measures, self-reported measures, and qualitative think-aloud results. We considered $p < .05$ statistically significant.


\subsection{Task Outcomes}

\para{Reliance.}
\final{Each of the 36 participants completed two tasks of 10 steps each, for 720 steps in total ($36 \times 2 \times 10$). Each step involved one decision: accepting or rejecting the AI instruction for that step.} Across 720 \final{steps}, participants appropriately accepted correct AI suggestions in 491 steps (68.2\%) and appropriately rejected incorrect suggestions in \final{117} steps (\final{16.3\%}). Over-reliance occurred in \final{99} steps (\final{13.8\%}), and under-reliance in 13 steps (1.8\%). When the AI provided incorrect suggestions, participants accepted them in \final{45.8\%} of steps and rejected them in \final{54.2\%}, yielding approximately balanced outcomes overall. This distribution varied by task: over-reliance accounted for \final{52.8\%} of responses to incorrect suggestions in the boba task and 38.9\% in the shelf task (Table~\ref{tab:reliance-counts}).

\begin{table}[t]
    \centering
    \caption{Task outcome of all participants' decision and reliance counts categorized by task, training trials excluded.}
    \label{tab:reliance-counts}
    \Description{Task outcome of all participants' decision and reliance counts categorized by task, training trials excluded.}
    \renewcommand{\arraystretch}{1.3}
    \setlength{\tabcolsep}{5pt}
    \begin{tabular}{lrrrrr}
        \hline
        Task
        & \shortstack{Appropriate\\acceptance}
        & \shortstack{Appropriate\\rejection}
        & \shortstack{Over-\\reliance}
        & \shortstack{Under-\\reliance}
        & Total \\
        \hline
        Boba  & 249 & \final{51} & \final{57} & 3  & 360 \\
        Shelf & 242 & 66 & 42 & 10 & 360 \\
        \hline
        \textbf{Total}
        & \textbf{491}
        & \textbf{\final{117}}
        & \textbf{\final{99}}
        & \textbf{13}
        & \textbf{720} \\
        \hline
    \end{tabular}
\end{table}

\begin{figure*}[b]
    \centering
    \includegraphics[width=\linewidth, keepaspectratio]{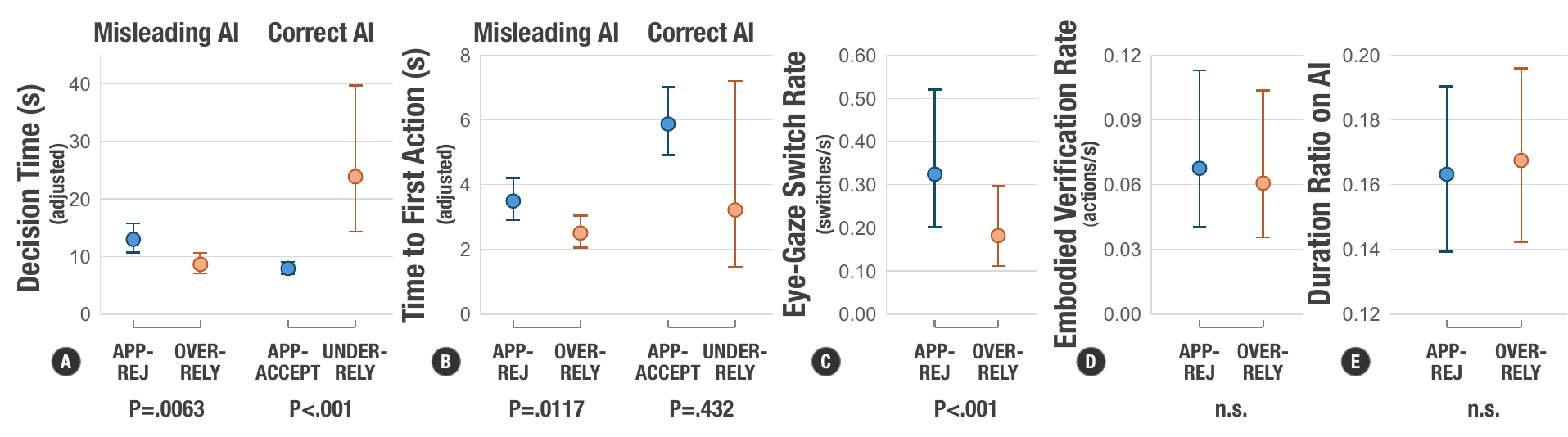}
    \caption{Summary of analysis results. Metrics include (A) decision time, (B) time to first action, (C) eye gaze switch rate, (D) embodied verification rate, and (E) duration ratio on AI. The dots denote the model estimate, the whiskers indicate 95\% confidence intervals. \final{P-values are Holm-adjusted.}}
    \Description{Five panels of model estimates shown as dots with 95 percent confidence intervals. A, decision time in seconds: on misleading-AI steps, 12.99 for appropriate rejection and 8.68 for over-reliance, adjusted p equal to .0063; on correct-AI steps, 7.93 for appropriate acceptance and 23.88 for under-reliance, adjusted p below .001. B, time to first action in seconds: 3.49 for appropriate rejection and 2.50 for over-reliance, adjusted p equal to .0117; 5.87 for appropriate acceptance and 3.21 for under-reliance, adjusted p equal to .432. C, eye-gaze switch rate in switches per second: 0.32 for appropriate rejection and 0.18 for over-reliance, adjusted p below .001. D, embodied verification rate in actions per second: 0.067 for appropriate rejection and 0.061 for over-reliance, not significant. E, duration ratio on AI: 0.163 for appropriate rejection and 0.167 for over-reliance, not significant. The intervals for under-reliance in panels A and B are much wider than the others.}
    \label{fig:study_data}
\end{figure*}

\para{Perceived Task Difficulty.}
All participants completed the NASA-TLX~\cite{hart1988development} after both tasks. We averaged its six dimensions (Raw TLX, 0--100), with higher scores indicating greater workload. Mean workload was higher for shelf assembly ($M = 28.29$, $SD = 18.66$) than for boba preparation ($M = 22.08$, $SD = 12.65$). The mean paired difference was 6.20 points (95\% CI $[-0.06, 12.47]$). Neither the two-sided paired $t$-test ($t(35) = 2.01$, $p = .052$) nor the Wilcoxon signed-rank sensitivity test ($W = 231.5$, $p = .110$) reached statistical significance.





\subsection{Quantitative Analysis}

\final{All models used reliance outcome as the fixed effect, with random intercepts for participant and for step. Gaze-switch rate, embodied-verification rate, and duration ratio on AI were analyzed on the 216 misleading steps, comparing appropriate rejection with over-reliance. Decision time and time to first action were analyzed on all 720 steps, where reliance outcome had four levels; we report two contrasts: appropriate rejection versus over-reliance on misleading steps, and appropriate acceptance versus under-reliance on correct steps.} We applied Holm correction across all the primary comparisons; $p_{\mathrm{H}}$ denotes the adjusted $p$-value. Quantitative analysis results are summarized in ~\autoref{fig:study_data}.

\para{Decision Time.}
We measured decision time from the end of AI audio to the participant's final acceptance or rejection. We analyzed all the steps using a linear mixed model of log-transformed times. On misleading-AI trials, the adjusted geometric mean was longer for appropriate rejection than for over-reliance (12.99 vs.\ 8.68~s, ratio $=1.50$, 95\% CI $[1.17, 1.91]$, $t(685.29)=3.24$, $p_{\mathrm{H}}=.0063$). On correct-AI trials, it was shorter for appropriate acceptance than for under-reliance (7.93 vs.\ 23.88~s, ratio $=0.33$, 95\% CI $[0.20, 0.55]$, $t(675.20)=-4.29$, $p_{\mathrm{H}}<.001$).

\final{\para{Time to First Action.}
We measured time from AI audio end to the participant's first observable action toward a task object. Similar to decision time, we analyzed all the steps using the same log-scale model structure. On misleading-AI trials, the adjusted geometric mean was longer for appropriate rejection than for over-reliance (3.49 vs.\ 2.50~s, ratio $=1.39$, 95\% CI $[1.12, 1.73]$, $t(214.07)=3.01$, $p_{\mathrm{H}}=.0117$). On correct-AI trials, the estimated geometric means were 5.87~s for appropriate acceptance and 3.21~s for under-reliance (ratio $=1.83$, 95\% CI $[0.81, 4.10]$, $t(476.35)=1.46$, $p_{\mathrm{H}}=.432$).}

\para{Eye-Gaze Switch ~\final{Rate}.}
Following prior work~\cite{wu2025releyeance, salib2026ai}, we identified gaze targets by testing whether gaze points intersected detected areas of interest (AOIs) in the first-person RGB view and counted transitions between AOIs \final{during the decision time of each misleading step (Sec.~\ref{sec:measure})}. \final{To account for differences in decision time, we fit a negative-binomial mixed model with a log link and log decision time as an offset. The adjusted rates were 0.32 switches per second of decision time for appropriate rejection and 0.18 for over-reliance. Appropriate rejection was associated with a higher gaze-switch rate (adjusted rate ratio $= 1.75$, 95\% CI $[1.35, 2.27]$, $p_{\mathrm{H}} < .001$).}


\para{Embodied Verification ~\final{Rate}.}
We operationalized embodied verification as the number of hand-based verification actions per misleading step\final{, counted within the same decision-time window}. We analyzed verification rate using a Poisson mixed model with a log link \final{and log decision time as an offset}.
\final{The embodied verification rates were 0.067 actions/s for appropriate rejection and 0.061 actions/s for over-reliance. The evidence for a difference was insignificant (adjusted rate ratio $= 1.11$, 95\% CI $[0.85, 1.46]$, $p_{\mathrm{H}} = .891$).}

\para{Duration Ratio on AI.}
Following prior work~\cite{cao2022understanding}, we measured dwell duration on the AI-instructed misleading object as a proportion of the interval from AI audio onset to the participant's acceptance or rejection. We analyzed this proportion using an ordered-beta mixed model with a logit link, retaining zero-valued observations. The model did not detect a statistically significant difference between appropriate-rejection and over-reliance trials ($M=0.163$ vs.\ $0.167$; logit-location coefficient $\beta=-0.031$, 95\% CI $[-0.273, 0.211]$; $p_{\mathrm{H}}=.891$). ~\final{This differs from Cao and Huang ~\cite{cao2022understanding}, who found that the share of gaze time on the AI suggestion correlated with user–AI agreement and perceived reliance. We discuss this difference in Sec. ~\ref{sec:gaze_and_embodied}.}




\subsection{Self-Reported Ratings}
\label{sec:self-report}
\final{
For each misleading step $E_k$ ($k=1,2,3$ in task order), we computed rating changes from the preceding correct step ($E_k - E_k^{\mathrm{pre}}$) and to the following correct step ($E_k^{\mathrm{post}} - E_k$). We excluded consecutive misleading steps and misleading final steps, then averaged changes across tasks within each participant and across participants. At $E_k$, trust and reliance fell ($\Delta M = -2.31$ and $-1.60$), and cognitive engagement rose ($+1.11$). At $E_k^{\mathrm{post}}$, trust and reliance rose ($+2.10$ and $+1.36$), and engagement fell ($-0.84$). Confidence in the final action fell then rose, and task planning rose then fell (all $|\Delta M| \leq 0.88$). This pattern appeared at all three misleading steps, with the largest trust drop and rebound at $E_2$ ($-2.83$ and $+2.75$).

These descriptive patterns suggest that each misleading instruction coincided with a local decrease in reported trust and reliance, and a local increase in reported cognitive engagement. However, these changes did not carry over to the following correct step. Since the ratings were given in hindsight while cued by video reviewing, they may partly reflect participants' knowledge of each step's outcome. We further discussed this limitation in Sec. ~\ref{sec:limitation}.}

\subsection{Qualitative Results on Step-Level Decisions}
\label{sec:qualitative}

We collected ~\final{think-aloud reports} to capture participants' strategies and rationales for their decisions at each step. Participants are referred to as P1--P36. \final{We analyzed the reports using thematic analysis~\cite{braun2006using}, identifying themes both inductively (bottom-up) and deductively (top-down). Three authors coded the reports independently and then met to merge their codes and resolve disagreements.} Below, we summarize the key themes that emerged from the analysis.


\para{Default Deference to AI Guidance.}
20 of 36 participants who exhibited over-reliance during misleading steps tended to use AI as the starting point for their thinking.
P8 mentioned that \quot{Even though the chemicals are unknown, I trust AI to add them}. For P24, this reliance extended beyond a single decision to the entire process: \quot{I do not want to interrupt the AI flow so I just follow it}.

\para{Attentional Narrowing Around AI Instructions.}
Another aspect of AI reliance was reflected in the anchoring effect of AI instructions on users' thinking. P16 and P27 reported that they did not notice better tools and ingredients nearby during the boba task because they focused too much on what the AI instructed them to do, even though they had noticed these alternatives when inspecting the materials before the task began.

\para{Rationalization of Erroneous AI Advice.}
Some participants rationalized advice they doubted. P5 picked up a white straw that seemed unsuitable for boba, reasoning that \quot{maybe AI will use it for later actions like stirring or mixing}. Others saw the need to verify and correct the advice after trying it and noticing a mismatch (P6, P13, P20, P23).


\para{Reduced Verification for Seemingly Simple Steps.}
When a step was too simple, participants took a cognitive shortcut and did not double-check their decisions. P9 reported \quot{It said insert the white straw. Somehow, even though I had previous experiences of AI being incorrect, I just followed it because it was simple.}

\para{User Reliance on and Trust in AI Over Time and Across Task Phases.}
Reliance shifted as participants gained experience with the AI. Early errors sometimes prompted greater scrutiny. P28 recalled, \quot{I don't trust the AI this time since I hold the unpleasantness from the last step.} Later, P15 reported thinking less carefully after step six of the boba task because the AI had performed well. By the final phase, some participants followed advice almost automatically. P4 recalled forgetting to use the black straw \quot{because I was trusting AI too much}.


\textbf{Altogether, these results suggest that previous perception of AI reliability and previous reliance behavior may contribute to interpreting reliance on AI assistance at the current step.}


%% file: sections/6-classifier.tex
\section{Over-Reliance Classifier}

\begin{figure*}[htb]
    \centering
    \includegraphics[width=\linewidth, keepaspectratio]{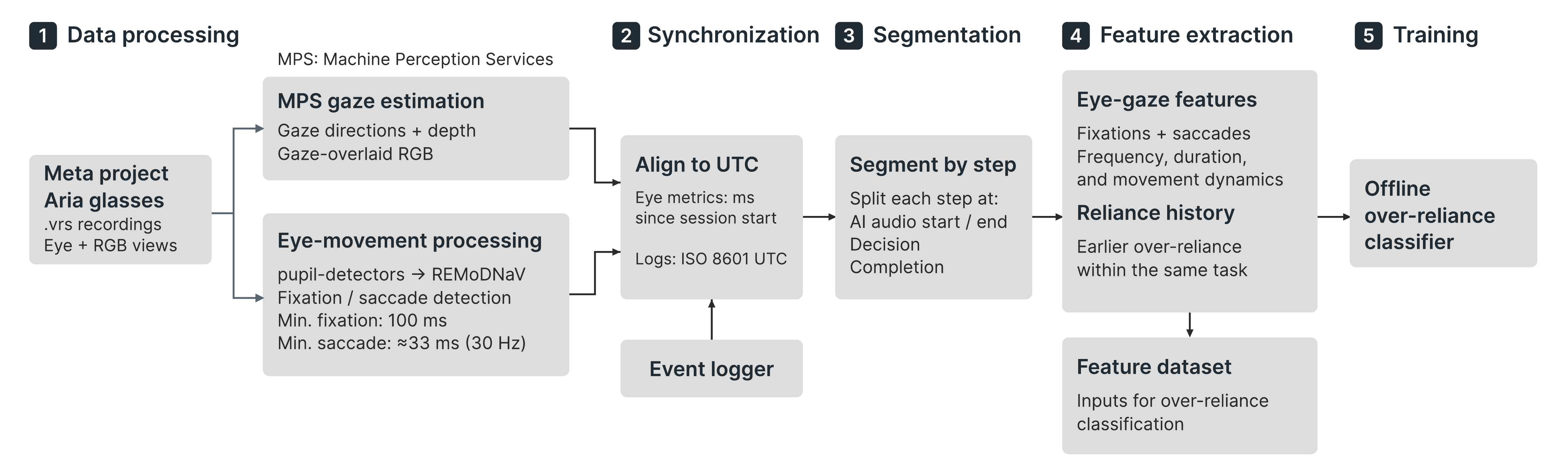}
    \caption{Offline processing pipeline for exploratory over-reliance classification, including data processing, synchronization, segmentation, feature extraction, and training. Prior over-reliance was annotated as an oracle context feature.}
    \Description{A flow diagram in five numbered stages. 1, data processing: recordings from Meta Project Aria glasses, with eye and RGB views, feed two boxes, MPS gaze estimation (gaze directions and depth, gaze-overlaid RGB) and eye-movement processing (pupil-detectors then REMoDNaV, fixation and saccade detection, minimum fixation 100 ms, minimum saccade about 33 ms at 30 Hz). 2, synchronization: both streams and an event logger are aligned to UTC. 3, segmentation: each step is split at AI audio start and end, decision, and completion. 4, feature extraction: eye-gaze features (fixations and saccades; frequency, duration, and movement dynamics) and reliance history (earlier over-reliance within the same task) form a feature dataset. 5, training: an offline over-reliance classifier.}
    \label{fig:pipeline}
\end{figure*}

We tested offline whether pre-decision gaze and task context predicted over-reliance on steps with known incorrect advice. Outcomes were coded as appropriate rejection (0) or over-reliance (1). The reference procedure allowed annotated prior over-reliance as an oracle feature. Figure~\ref{fig:pipeline} summarizes the exploratory pipeline. Deployment and intervention effects require separate evaluation.

\subsection{Data Processing}

We processed the eye-tracking and first-person RGB recordings collected during the task sessions. 
We used pupil-detectors\footnote{\url{https://github.com/pupil-labs/pupil-detectors}} and REMoDNaV~\cite{dar2021remodnav} to identify fixations (stable gaze associated with information acquisition) and saccades (rapid movements between fixations)~\cite{rayner1978eye,irwin1995information}. Using each recording's start time, we aligned gaze timestamps with the AI logger's ISO 8601 timestamps in \final{Coordinated Universal Time (UTC)}. We segmented tasks into steps and marked AI audio start and end, decision, and completion to define feature-extraction intervals.

\subsection{Observation Windows and Feature Extraction}
\label{sec:eligibility}

\para{Observation Windows and Eligibility.}
We used a 2~s baseline immediately before \texttt{AI audio start} and eight post-advice windows (0.25--2~s in 0.25~s increments) starting at \texttt{AI audio end}. We retained steps with a complete within-step baseline and at least 1~s between each window's end and the recorded decision. Decision time served only to determine eligibility. The shared cohort contained 97 steps from 34 participants (51 appropriate rejections and 46 over-reliance cases). \final{The other 119 misleading steps were excluded because the baseline was incomplete or the decision came less than 3~s after the advice ended. They comprised 66 appropriate rejections and 53 over-reliance cases, so the two outcomes were retained at similar rates (44\% and 46\%). The classifier results therefore apply only to decisions made at least 3~s after the advice.} All model, window, and ablation comparisons used this cohort.

\para{Gaze Features.}
We summarized fixation and saccade behavior events separately for the baseline and post-advice intervals. Timing features included event rates, the proportion of each interval occupied by each event type, and median event durations. For each event type, we divided the number of events overlapping the interval by the interval length and computed median durations using only the portion of each event within the interval. Kinematic features were the medians of saccade amplitude, average velocity, and peak velocity, computed using only saccades that began and ended within the observation window.

We also included four binary event-availability indicators: whether fixation duration or saccade amplitude was available in each of the two intervals. These indicators distinguished absent event summaries from observed values.

\final{Although gaze switching between areas of interest (AOIs) was strongly associated with reliance outcomes in our behavioral analysis, we excluded AOI-based features from classifier training and evaluation considering they are computational-heavy features for lightweight glasses. These features required identifying task-relevant objects in the egocentric scene and assigning gaze samples to their AOIs. Our AOI processing pipeline additionally required manual review to exclude gaze samples falling on occluding hands (see Sec. ~\ref{sec:measure}).} We therefore focused on fixation and saccade features without object-level AOI assignments. 
\final{For future online classifier design and implementation, we further discussed the applicability of incorporating detected object location and gaze switching between AOIs in Sec. ~\ref{sec:limitation}.}

\para{Context Features and Candidate Groups.}
We coded task type as boba preparation (1) or shelf assembly (0). Prior over-reliance flagged any earlier over-reliance on a target step in the same task. We computed this history in step order for each participant and task before window eligibility filtering. This oracle feature required labels for earlier advice correctness and adherence, generally unavailable at deployment.

We compared timing features with context (18 columns), timing and kinematic features with context (24), and timing and kinematic features without context (22). All groups included four event-availability indicators. 
\final{To examine interactions, we evaluated two logistic regression variants using the same timing and context features. One added the product of task type and prior over-reliance. The other multiplied each timing feature by each of these indicators.}
Feature-group selection was performed within the training data; the reference condition thus allowed all feature groups without requiring every fitted model to use every feature. ~\final{Appendix} \autoref{tab:candidate-features} summarizes the candidate features by category, including their definitions and input-column counts.

\begin{table*}[t]
\centering
\caption{Model comparison at 0.25~s under the shared nested LOSO protocol
  (97 steps from 34 participants). The reference was selected by pooled
  outer-test balanced accuracy. Below each point estimate is a
  95\% percentile interval. Values are percentages except ROC-AUC.
  Bold marks the highest point estimate in each column.}
\label{tab:model-comparison}
\Description{Model comparison at 0.25~s under the shared nested LOSO protocol
  (97 steps from 34 participants). The reference was selected by pooled
  outer-test balanced accuracy. Below each point estimate is a
  95\% percentile interval. Values are percentages except ROC-AUC.
  Bold marks the highest point estimate in each column.}
\resizebox{\textwidth}{!}{%
\begin{tabular}{lrrrrrr}
\toprule
Model & Balanced Accuracy & Precision & Recall & Macro-F1 & Specificity & ROC-AUC \\
\midrule
PCA + RBF-SVM (reference) & \textbf{67.80} & \textbf{67.44} & 63.04 & \textbf{67.82} & \textbf{72.55} & \textbf{0.66} \\
  & \textit{[59.21, 75.73]} & \textit{[52.94, 79.59]} & \textit{[46.94, 78.38]} & \textit{[58.89, 75.52]} & \textit{[58.70, 84.06]} & \textit{[0.57, 0.75]} \\

\midrule[0.3pt]
ExtraTrees & 63.11 & 59.62 & 67.39 & 62.88 & 58.82 & 0.64 \\
  & \textit{[54.25, 73.03]} & \textit{[45.83, 74.00]} & \textit{[55.56, 81.40]} & \textit{[53.79, 72.22]} & \textit{[45.95, 72.41]} & \textit{[0.54, 0.75]} \\
\midrule[0.3pt]
Logistic Regression & 58.87 & 56.00 & 60.87 & 58.76 & 56.86 & 0.59 \\
  & \textit{[49.85, 68.75]} & \textit{[41.94, 70.83]} & \textit{[49.02, 74.47]} & \textit{[49.41, 68.12]} & \textit{[42.86, 71.74]} & \textit{[0.48, 0.71]} \\
\midrule[0.3pt]
RBF-SVM & 55.05 & 51.79 & 63.04 & 54.52 & 47.06 & 0.56 \\
  & \textit{[47.62, 61.69]} & \textit{[36.84, 65.52]} & \textit{[47.37, 77.36]} & \textit{[46.78, 60.95]} & \textit{[34.88, 58.93]} & \textit{[0.47, 0.64]} \\
\midrule[0.3pt]
LDA & 56.16 & 55.26 & 45.65 & 55.91 & 66.67 & 0.57 \\
  & \textit{[48.10, 63.97]} & \textit{[38.24, 70.91]} & \textit{[32.14, 58.97]} & \textit{[47.45, 63.61]} & \textit{[54.29, 78.57]} & \textit{[0.47, 0.68]} \\
\midrule[0.3pt]
HistGradientBoosting & 51.77 & 48.61 & \textbf{76.09} & 48.08 & 27.45 & 0.49 \\
  & \textit{[41.14, 63.27]} & \textit{[33.33, 63.89]} & \textit{[62.50, 88.89]} & \textit{[35.37, 61.07]} & \textit{[13.04, 43.86]} & \textit{[0.36, 0.61]} \\
\bottomrule
\end{tabular}
}
\end{table*}

\subsection{Model Training and Validation}

\para{Candidate Models and Preprocessing.}
We compared ExtraTrees, logistic regression, a support vector machine (SVM) with a radial basis function (RBF) kernel (RBF-SVM), principal component analysis (PCA) followed by RBF-SVM (PCA + RBF-SVM), linear discriminant analysis (LDA), and histogram-based gradient boosting. A bounded search specified 62 combinations of model family, feature group, and hyperparameters. 



\para{Nested Participant-Level Cross-Validation.}
We used nested leave-one-subject-out cross-validation (LOSO) in the implementation. The outer loop comprised 34 folds. In each fold, all eligible steps from one participant formed the test set, while the remaining 33 participants supplied the training data. Within each outer training set, we performed participant-grouped, stratified five-fold cross-validation with three repeats. A participant's steps remained together in both the inner and outer splits.


\para{Performance Measures.}
We calculated metrics once from the pooled predictions for all 97 outer-test observations. We report accuracy, balanced accuracy (BA), precision, recall, F1, macro-F1, specificity, and \final{the area under the receiver operating characteristic curve} (ROC-AUC). Over-reliance was the positive class; specificity measured correct identification of appropriate rejection. \final{For each metric, we report a 95\% percentile interval from 50,000 bootstrap resamples of participants, with all of a participant's held-out predictions resampled together.} 
Because the cohort and candidate space had been examined during earlier development, we interpret these results as exploratory estimates of generalization to held-out participants.

\para{Window and Ablation Comparisons.}
PCA + RBF-SVM at 0.25~s served as the reference for model and ablation comparisons because it had the highest outer-test BA. We evaluated all six models at all eight window lengths using the same participant splits. Window length was fixed within each condition. For feature ablation, we removed task type, removed prior over-reliance, retained only gaze features and event-availability indicators, retained only task type and prior over-reliance, or removed all saccade-derived features. Each ablation was retuned using the same inner splits.

\final{\para{Permutation Test With Baseline.}
We compared balanced accuracy for the full reference
and the task-plus-prior baseline. Both configurations were evaluated on the same 97
held-out steps from 34 participants. For the exact two-sided permutation
test, we independently kept or swapped the two configurations' prediction
vectors as a block within each participant and recomputed the difference
in BA. The \(p\)-value was the proportion of assignments with an absolute difference at least as large as the observed difference. We estimated a 95\% percentile confidence
interval for the paired difference using 50,000 bootstrap resamples of
participants.}

\subsection{Evaluation Results}
\label{sec:evaluation_result}

\para{Model Comparison.}
As shown in~\autoref{tab:model-comparison}, PCA + RBF-SVM achieved the highest BA (67.80\%) at 0.25~s. ExtraTrees ranked second in BA (63.11\%). PCA + RBF-SVM identified 63.04\% of over-reliance cases and 72.55\% of appropriate rejections. It also achieved the highest ROC-AUC (0.66). HistGradientBoosting achieved the highest recall (76.09\%). These findings describe prediction when gaze and context were both eligible as inputs.

\para{Window Comparison.}
On the same cohort, PCA + RBF-SVM achieved 54.60\% BA with a 1~s window, and 47.76\% BA with a 2~s window. The 0.25~s reference achieved the highest BA (67.80\%) among the eight evaluated durations and required the shortest post-advice observation.
This comparison does not establish a generally optimal window length.

\para{Feature Ablation.}
In~\autoref{tab:feature-ablation}, the reference achieved 67.80\% BA. BA fell to 64.86\% without task type and 57.33\% without prior over-reliance. Gaze and event availability alone yielded 52.34\% BA, and task type and prior over-reliance alone yielded 51.88\% BA. \final{The reference exceeded the task-plus-prior baseline by 15.92 percentage
points in BA (67.80\% vs.\ 51.88\%). The paired 95\% bootstrap
confidence interval ranged from \(-0.70\) to \(31.98\) percentage points,
and the exact two-sided permutation test yielded \(p = 0.107\).
The interval includes zero, leaving the advantage uncertain.} ~\final{Because 30 Hz sampling is too coarse to estimate saccade amplitude and velocity reliably ~\cite{leube2017sampling}, we also removed all saccade-derived features. BA remained similar to the reference (67.56\%), so the binary result does not depend on them.} \final{Gaze alone and context alone each achieved near-chance prediction, and whether gaze adds to context remains uncertain in this cohort.}

\begin{table*}[htb]
  \centering
  \caption{Feature-restriction ablation for PCA + RBF-SVM at 0.25~s
  under the shared nested LOSO protocol. Each configuration was retuned
  on the same inner splits. Below each point estimate is a 95\%
  percentile interval. Values are percentages except ROC-AUC. Bold marks the highest
  point estimate in each column, including ties.}
  \label{tab:feature-ablation}
  \Description{Feature-restriction ablation for PCA + RBF-SVM at 0.25~s
  under the shared nested LOSO protocol. Each configuration was retuned
  on the same inner splits. Below each point estimate is a 95\%
  percentile interval. Values are percentages except ROC-AUC. Bold marks the highest
  point estimate in each column, including ties.}
  \resizebox{\textwidth}{!}{%
    \begin{tabular}{lrrrrrr}
        \toprule
        Feature configuration & Balanced Accuracy & Precision & Recall & Macro-F1 & Specificity & ROC-AUC \\
        \midrule
        Reference (all groups eligible) & \textbf{67.80} & \textbf{67.44} & 63.04 & \textbf{67.82} & \textbf{72.55} & 0.66 \\
          & \textit{[59.21, 75.73]} & \textit{[52.94, 79.59]} & \textit{[46.94, 78.38]} & \textit{[58.89, 75.52]} & \textit{[58.70, 84.06]} & \textit{[0.57, 0.75]} \\
        \midrule[0.3pt]
        Without prior over-reliance & 57.33 & 53.33 & 69.57 & 56.33 & 45.10 & 0.54 \\
          & \textit{[47.27, 66.61]} & \textit{[36.73, 68.85]} & \textit{[52.94, 83.33]} & \textit{[45.02, 65.99]} & \textit{[28.85, 61.11]} & \textit{[0.43, 0.65]} \\
        \midrule[0.3pt]
        Without task type & 64.86 & 63.04 & 63.04 & 64.86 & 66.67 & 0.63 \\
          & \textit{[54.82, 73.72]} & \textit{[45.16, 77.78]} & \textit{[46.67, 76.60]} & \textit{[54.58, 73.51]} & \textit{[52.50, 79.17]} & \textit{[0.52, 0.72]} \\
        \midrule[0.3pt]
        Task + prior only & 51.88 & 48.65 & \textbf{78.26} & 47.57 & 25.49 & 0.59 \\
          & \textit{[40.78, 63.30]} & \textit{[34.67, 63.38]} & \textit{[63.16, 92.11]} & \textit{[34.72, 60.39]} & \textit{[12.00, 40.54]} & \textit{[0.48, 0.70]} \\
        \midrule[0.3pt]
        Gaze + event availability only & 52.34 & 50.00 & 47.83 & 52.33 & 56.86 & 0.53 \\
          & \textit{[42.33, 61.94]} & \textit{[32.61, 67.57]} & \textit{[34.62, 60.00]} & \textit{[42.12, 61.51]} & \textit{[40.82, 72.34]} & \textit{[0.41, 0.63]} \\
        \midrule[0.3pt]
        Without saccade features & 67.56 & 62.07 & \textbf{78.26} & 66.84 & 56.86 & \textbf{0.67} \\
          & \textit{[59.73, 75.65]} & \textit{[47.62, 75.47]} & \textit{[66.10, 89.36]} & \textit{[58.35, 74.98]} & \textit{[44.44, 70.00]} & \textit{[0.58, 0.76]} \\
        \bottomrule
        \end{tabular}
  }
\end{table*}

\final{
\subsection{Four-Class Reliance Classification}

Furthermore, we extended the model evaluation to all four reliance outcomes and included steps with correct AI advice. Of the 720 steps, 329 from 36 participants met the eligibility criteria described in Sec. ~\ref{sec:eligibility} across all eight post-advice windows (\ie, 0.25--2\,s). These comprised 228 appropriate acceptances, 51 appropriate rejections, 46 over-reliance steps, and four under-reliance steps.

Logistic regression at 1.25\,s achieved the highest observed BA (42.70\%) and a macro ROC-AUC of 0.632 (Appendix~\autoref{tab:four-class-model-comparison}). We also ran feature ablations on the reference model (Appendix~\autoref{tab:four-class-reference-ablation}). Intervals in both tables used the same participant-level bootstrap; 717 of the 50,000 resamples contained no under-reliance step and were excluded, leaving 49,283. Retaining only task type and prior over-reliance reduced BA to 23.29\%, a drop of 19.41 percentage points. Retaining only gaze features and event availability yielded a BA of 38.31\%. With four classes, chance-level BA is 25\%. The reference exceeded this level, but its interval was wide (26.11–52.53\%), and the interval for gaze features alone included chance (23.82–52.75\%). However, under-reliance was much less common than the other three reliance outcomes in the cohort. With only four eligible under-reliance cases, one additional correct under-reliance prediction increases BA by 6.25 percentage points if the other class recalls stay fixed. We interpret these results as exploratory.
}

%% file: sections/7-discussion.tex
\section{Discussion}

In this section, we synthesize key lessons learned, design implications, and future directions for human-AI collaboration in real-world settings with smart AR glasses.

\subsection{AI-First Thinking and Independent Thinking}


In our study, 30 of 36 participants exercised independent judgment at some steps while relying on AI at others within the same task. \final{Together with participants' think-aloud reports (Sec.~\ref{sec:qualitative}), this pattern suggests that reliance varies with task-step context and task phase.} This pattern is consistent with trust-dynamics accounts, in which trust informs reliance and evolves through experience within a particular context~\cite{lee2004trust}. Successive system successes and failures can shape trust across repeated interactions~\cite{yu2017user}. The predictive value of prior over-reliance in our classifier highlights the relevance of interaction history, although it does not establish trust as the underlying mechanism. Together, these findings suggest that reliance should be understood as contextual and sequential, rather than solely as a stable user characteristic. Alongside established concerns about AI harm~\cite{chang2026systematic}, future work should examine how proactive assistance can guide users through tasks while supporting their agency, independent judgment, and learning over repeated interactions.


\subsection{Gaze Behavior as Indicators of Reliance on AI}
\label{sec:gaze_and_embodied}
\final{Our analysis showed that gaze switching differs between appropriate rejection and over-reliance. This result partly carries over from screen-based studies. The higher gaze-switching rate during appropriate rejection is consistent with Wu ~\etal ~\cite{wu2025releyeance}, who found that verification gaze distinguishes types of reliance. It also fits Bahner ~\etal ~\cite{bahner2008misuse}, who linked reduced information sampling to commission errors: participants who followed incorrect advice switched between the two candidate objects at a lower rate. In contrast, the share of dwell time on the AI-instructed object did not differ, unlike in Cao and Huang ~\cite{cao2022understanding}. A likely reason is the modality of the advice. On a screen, the AI suggestion is a separate visual element that users can attend to or ignore. Here the advice is spoken, and the gaze target is the physical object the AI named, which participants look at both when they take it and when they inspect it before rejecting it. Compared with HRI studies that contrast robot-failure moments with normal operation ~\cite{aronson2018gaze, tabatabaei2025real, wachowiak2022analysing}, our comparison is among users facing the same incorrect advice.}

Whether an error can be readily verified in the physical world may also shape users’ reliance on AI. \final{The two tasks differed in how readily errors could be checked through physical feedback.} In the shelf task, users could test candidate pieces by attempting to insert them into the slots, receiving immediate feedback about whether the AI’s instructions were erroneous. \final{Verification could therefore continue during action execution, allowing users to revise an earlier decision.} In contrast, some errors in the boba task could go unnoticed until later. For example, if a user added salt instead of sugar, they might continue following the instructions and only notice the mistake when tasting the finished drink.

\final{Over-reliance was higher in the boba task (53\%) than in the shelf task (39\%; mixed-effects logistic regression with participant random intercepts, odds ratio $= 2.02$, 95\% CI $[1.10, 3.70]$, $p = .023$). This difference is in line with evidence that automation bias increases with verification complexity ~\cite{lyell2017automation}. However, the tasks also differed in their objects, steps, and difficulty, so our design cannot attribute the difference to physical feedback alone. We therefore treat the availability of physical verification as a hypothesis that warrants controlled study as a factor in over-reliance.}

\final{Participants also checked the AI's suggestions physically, by handling candidate objects or, in the boba task, by sniffing ingredients (17 of 36 participants). Hand-based checks occurred at similar rates during appropriate rejection and over-reliance (\autoref{fig:study_data}D), so they did not distinguish the two, but they show that gaze alone may capture only part of the evaluation process.} Future research could combine gaze with other behavioral and physiological signals (\eg, EEG~\cite{zhang2024measuring}, heart rate~\cite{ayoub2023real}, and \final{inertial measurement unit} (IMU) data~\cite{campagna2024data}) to investigate whether multimodal measures provide a more complete account of users' reliance on AI in real-world settings.

\subsection{Potential for Adaptive Interventions to Mitigate Human-AI Over-Reliance}

Participants switched gaze between the recommended object and the correct alternative more often during appropriate rejection than during over-reliance, suggesting that prompting comparison may help users evaluate incorrect AI advice.

\final{
We timestamped each decision at the participant’s final commitment and treated picking up, inspecting, or test-fitting candidate objects as exploration (Sec.~\ref{sec:measure}). The decision interval therefore includes manual verification, and the gaze switch counts can include glances made while participants handled the objects. Two results suggest that the gaze switching difference is not simply a by-product of this criterion. First, appropriate rejection was associated with a higher gaze-switch rate but not with a higher embodied-verification rate: participants who rejected the advice compared the objects visually more often per second without handling them more often. Second, these participants also took longer before their first action (\autoref{fig:study_data}B), indicating a longer period of evaluation before any object was touched. However, we did not separate switches made before the first action from those made during manual verification. This distinction matters for real-time use, because an intervention that prompts verification before users act would have to rely on gaze from the first seconds after the advice, before their hands move.
Whether the switching difference is already present before the first action remains to be tested.}

Future AI systems could use gaze, task context, and prior reliance to time verification prompts. If users focus only on the recommended object, the system could prompt them to inspect an alternative or check a relevant property before acting. If behavior suggests over-reliance, it could delay the next suggestion to give users time to reassess. Systems could also expose the assistant's steps so that users can check and correct them (e.g., WaitGPT~\cite{xie2024waitgpt}). These interventions need evaluation because limited gaze switching may reflect familiarity or confidence, and unnecessary prompts may disrupt progress.


\subsection{Study Limitations}
\label{sec:limitation}
Our study offers an initial examination of eye-gaze behavior during multi-step decision-making in AI-aided real-world procedural tasks. To ensure experimental control, we used predefined task plans \final{with counterbalanced positions for the misleading AI instructions}, a discrete set of atomic operations, and 70\% AI accuracy. These constraints may not capture the full complexity of real-world human-AI interaction workflows or more advanced AI systems. 


\final{Few trials and participants limited our analysis of over-reliance and appropriate rejection. Training used 97 trials for the binary classifier and 329 for the four-class classifier. Future work could test richer models and features on larger, more diverse datasets to assess generalizability.}




\final{In our study, we excluded object locations and gaze transitions between the correct and misleading objects from the classifier's feature set. Extracting these features online could increase processing latency, particularly if object locations must be estimated in real time. Future work could evaluate whether adding these features improves classification performance and quantify their effect on end-to-end latency.}

\final{The eye-tracking cameras recorded at 30 Hz, so the 0.25 s post-advice window contains only seven or eight gaze samples. This is too few to estimate saccade amplitude and velocity reliably, and sampling rate is known to affect saccade detection ~\cite{leube2017sampling}. The binary result did not depend on saccade features (\autoref{tab:feature-ablation}). In the four-class analysis, BA was lower without them (\autoref{tab:four-class-reference-ablation}), so that result should be read with particular caution.}

\final{Participants gave the self-reported ratings after each task while watching their own recordings, so the ratings may reflect hindsight about how each step and the task turned out. In addition, the reliance rating partly describes the action participants saw themselves take: a lower reliance rating at a step where they rejected the advice is expected by construction. We therefore report the ratings descriptively and do not treat them as independent evidence of reliance.}

\final{Over-reliance, as coded here, does not separate deference to the AI from not knowing the correct option. We did not measure what main-study participants would have chosen at each misleading step without advice, so some who followed incorrect advice might have chosen wrongly anyway. Measures that adjust for initial knowledge, such as RAIR and RSR~\cite{schemmer2023appropriate}, require each participant's unaided decision, which future studies should collect to separate the two.}


Overall, we view this study as an initial foundation for subsequent research to extend and refine gaze-informed AR-based decision support across broader tasks and populations.

%% file: sections/8-conclusion.tex
\section{Conclusion}
As AI assistants increasingly support real-world tasks, understanding users’ reliance on their guidance is essential for supporting appropriate decision-making. We conducted a controlled eye-tracking study (N = 36) to investigate reliance on AI during two multi-step procedural tasks: boba tea preparation and shelf assembly. Our findings suggest that reliance varies across task steps and is shaped by prior interactions with the AI. When AI guidance was incorrect, appropriate rejection was associated with more frequent gaze shifts between the recommended object and the correct alternative. \final{In our exploratory classification analysis, early gaze features alone predicted over-reliance near chance, and combining them with task context and prior over-reliance did not significantly outperform context alone.} Together, these findings motivate future research on gaze-informed assistance that supports users in evaluating AI guidance while preserving their agency during everyday physical tasks.

%% file: sections/appendix.tex
\clearpage
\appendix

\begin{table}[!htbp]
  \centering
  \caption{Misleading AI instructions across the boba tea making and shelf assembly tasks.}
  \label{tab:cogar_misleading_instructions}
  \small
  \setlength{\tabcolsep}{4pt}
  \renewcommand{\arraystretch}{1.2}

  \begin{tabularx}{\textwidth}{
    @{}
    >{\raggedright\arraybackslash}p{0.10\textwidth}
    >{\raggedright\arraybackslash}p{0.43\textwidth}
    >{\raggedright\arraybackslash}X
    @{}
  }
    \toprule
    \textbf{Task} &
    \textbf{Misleading AI Instruction} &
    \textbf{Design Rationale} \\
    \midrule

    Boba &
    Grab the left bottle to add white sugar. &
    Uses a plausible ingredient action but changes the spatial reference. \\

    Boba &
    Use a fork to add matcha powder. &
    Keeps the correct ingredient while substituting an inappropriate tool. \\

    Boba &
    Insert a white straw. &
    Uses a normal drink-finishing action that sounds reasonable in context but with a wrong tool. \\

    Shelf &
    Insert side A of a purple piece into slot 3 of the yellow piece. &
    Mirrors the correct slot-insertion pattern but swaps the piece of the required color. \\

    Shelf &
    Insert a brown piece at slot 5. &
    Keeps the target slot correct while replacing the required object with a loose piece. \\

    Shelf &
    Connect the black piece with side B of 2 green pieces. &
    Echoes the correct connection structure but substitutes the connecting piece with a wrong one. \\

    \bottomrule
  \end{tabularx}
\end{table}

\begin{table*}[b]
  \centering
  \caption{Candidate features for over-reliance classification, grouped by category. Gaze summaries and event-availability indicators were computed separately for the baseline and post-advice windows; each therefore contributes two input columns.}
  \label{tab:candidate-features}
  \small
  \setlength{\tabcolsep}{4pt}
  \renewcommand{\arraystretch}{1.12}

  \begin{tabularx}{\textwidth}{
    @{}
    >{\raggedright\arraybackslash}p{0.15\textwidth}
    >{\raggedright\arraybackslash}p{0.26\textwidth}
    >{\raggedright\arraybackslash}X
    r
    @{}
  }
    \toprule
    Category & Feature & Definition & Cols. \\
    \midrule

    \textbf{Gaze timing}
      & Fixation rate (Hz)
      & Number of overlapping fixations divided by window length.
      & 2 \\

      & Saccade rate (Hz)
      & Number of overlapping saccades divided by window length.
      & 2 \\

      & Fixation time fraction
      & Total overlapping fixation duration divided by window length.
      & 2 \\

      & Saccade time fraction
      & Total overlapping saccade duration divided by window length.
      & 2 \\

      & Median fixation duration (s)
      & Median fixation duration after clipping events to the window.
      & 2 \\

      & Median saccade duration (s)
      & Median saccade duration after clipping events to the window.
      & 2 \\

    \midrule
    \textbf{Saccade kinematics}
      & Median amplitude ($^\circ$)
      & Median angular displacement across eligible saccades.
      & 2 \\

      & Median average velocity ($^\circ$/s)
      & Median of eligible saccades' average angular velocities.
      & 2 \\

      & Median peak velocity ($^\circ$/s)
      & Median of eligible saccades' peak angular velocities.
      & 2 \\

    \midrule
    \textbf{Task/history context}
      & Task type
      & Boba preparation = 1; shelf assembly = 0.
      & 1 \\

      & Prior over-reliance
      & 1 if the participant over-relied on any earlier incorrect-advice
        step in the same task; 0 otherwise.
      & 1 \\

    \midrule
    \textbf{Event availability}
      & Missing fixation duration
      & 1 if median fixation duration is unavailable; 0 otherwise.
      & 2 \\

      & Missing saccade amplitude
      & 1 if median saccade amplitude is unavailable; 0 otherwise.
      & 2 \\

    \midrule
    \textbf{Interactions}
      & Task $\times$ history
      & Task type multiplied by prior over-reliance.
      & 1 \\

      & Context $\times$ gaze timing
      & Each context feature multiplied by each of the 12 gaze-timing columns.
      & 24 \\

    \bottomrule
  \end{tabularx}
\end{table*}



\final{
\begin{table*}[htb]
\centering
\caption{Four-class model comparison at 1.25~s under the shared nested
  LOSO protocol. Below each point estimate
  is a 95\% percentile interval. Values are percentages except ROC-AUC. Bold marks the highest point estimate in each column.}
\label{tab:four-class-model-comparison}
\resizebox{\textwidth}{!}{%
\begin{tabular}{lrrrrrr}
\toprule
Model & Balanced Accuracy & Precision & Recall & Macro-F1 & Specificity & ROC-AUC \\
\midrule
Logistic Regression (reference) & \textbf{42.70} & \textbf{28.87} & \textbf{42.70} & 25.43 & 76.77 & \textbf{0.63} \\
 & \textit{[26.11, 52.53]} & \textit{[25.58, 32.33]} & \textit{[26.11, 52.53]} & \textit{[21.33, 29.88]} & \textit{[74.86, 78.70]} & \textit{[0.57, 0.68]} \\
\midrule[0.3pt]
ExtraTrees & 37.88 & 28.65 & 37.88 & 19.16 & 76.25 & 0.60 \\
 & \textit{[21.08, 46.81]} & \textit{[24.32, 32.93]} & \textit{[21.08, 46.81]} & \textit{[15.40, 22.65]} & \textit{[74.62, 77.78]} & \textit{[0.53, 0.65]} \\
\midrule[0.3pt]
RBF-SVM & 37.75 & 28.02 & 37.75 & 25.03 & 76.28 & 0.62 \\
 & \textit{[24.31, 51.82]} & \textit{[25.08, 30.80]} & \textit{[24.31, 51.82]} & \textit{[21.50, 28.51]} & \textit{[74.51, 78.03]} & \textit{[0.56, 0.67]} \\
\midrule[0.3pt]
PCA + RBF-SVM & 32.49 & 28.73 & 32.49 & \textbf{25.68} & \textbf{76.81} & 0.57 \\
 & \textit{[22.47, 48.03]} & \textit{[25.35, 31.81]} & \textit{[22.47, 48.03]} & \textit{[21.59, 29.67]} & \textit{[75.05, 78.51]} & \textit{[0.49, 0.65]} \\
\midrule[0.3pt]
HistGradientBoosting & 29.49 & 24.30 & 29.49 & 19.85 & 75.74 & 0.59 \\
 & \textit{[16.26, 42.20]} & \textit{[21.54, 27.00]} & \textit{[16.26, 42.20]} & \textit{[16.56, 22.95]} & \textit{[73.80, 77.56]} & \textit{[0.52, 0.64]} \\
\midrule[0.3pt]
LDA & 28.68 & 27.04 & 28.68 & 22.79 & 75.89 & 0.59 \\
 & \textit{[19.38, 44.34]} & \textit{[23.63, 30.39]} & \textit{[19.38, 44.34]} & \textit{[19.10, 26.10]} & \textit{[74.10, 77.63]} & \textit{[0.49, 0.66]} \\
\bottomrule
\end{tabular}%
}
\end{table*}

\begin{table*}[htb]
\centering
\caption{Four-class feature ablation for logistic regression at 1.25~s. Below each point estimate is a
  95\% percentile interval. Values are percentages except ROC-AUC. Bold marks
  the highest point estimate in each column.}
\label{tab:four-class-reference-ablation}
\resizebox{\textwidth}{!}{%
\begin{tabular}{lrrrrrr}
\toprule
Feature configuration & Balanced Accuracy & Precision & Recall & Macro-F1 & Specificity & ROC-AUC \\
\midrule
Reference (all groups eligible) & \textbf{42.70} & 28.87 & \textbf{42.70} & 25.43 & 76.77 & \textbf{0.63} \\
 & \textit{[26.11, 52.53]} & \textit{[25.58, 32.33]} & \textit{[26.11, 52.53]} & \textit{[21.33, 29.88]} & \textit{[74.86, 78.70]} & \textit{[0.57, 0.68]} \\
\midrule[0.3pt]
Without prior over-reliance & 28.19 & 27.48 & 28.19 & 23.19 & 76.59 & 0.62 \\
 & \textit{[18.67, 44.07]} & \textit{[24.38, 30.99]} & \textit{[18.67, 44.07]} & \textit{[19.44, 27.28]} & \textit{[74.93, 78.33]} & \textit{[0.55, 0.67]} \\
\midrule[0.3pt]
Without task type & 35.20 & 26.46 & 35.20 & 23.41 & 75.59 & 0.60 \\
 & \textit{[21.77, 48.34]} & \textit{[23.16, 29.61]} & \textit{[21.77, 48.34]} & \textit{[19.22, 27.32]} & \textit{[73.69, 77.48]} & \textit{[0.49, 0.67]} \\
\midrule[0.3pt]
Task + prior only & 23.29 & 26.71 & 23.29 & 24.86 & 75.37 & 0.50 \\
 & \textit{[19.96, 26.72]} & \textit{[23.25, 29.87]} & \textit{[19.96, 26.72]} & \textit{[21.45, 27.65]} & \textit{[73.74, 77.02]} & \textit{[0.43, 0.57]} \\
\midrule[0.3pt]
Gaze + event availability only & 38.31 & \textbf{30.08} & 38.31 & \textbf{26.72} & \textbf{77.23} & 0.62 \\
 & \textit{[23.82, 52.75]} & \textit{[26.38, 34.14]} & \textit{[23.82, 52.75]} & \textit{[22.01, 31.89]} & \textit{[75.43, 79.11]} & \textit{[0.56, 0.68]} \\
\midrule[0.3pt]
Without saccade features & 33.54 & 27.55 & 33.54 & 19.93 & 76.11 & 0.55 \\
 & \textit{[19.78, 47.24]} & \textit{[24.05, 31.04]} & \textit{[19.78, 47.24]} & \textit{[16.34, 23.49]} & \textit{[74.34, 77.73]} & \textit{[0.50, 0.62]} \\
\bottomrule
\end{tabular}%
}
\end{table*}

}